\documentclass[sigconf,nonacm]{acmart}
\usepackage{multirow} 

\newcommand{\optionalvalue}[1]{N/A}

\AtBeginDocument{%
  }

\setcopyright{none}
\renewcommand\footnotetextcopyrightpermission[1]{}
\usepackage{xcolor}

\acmDOI{}
\acmISBN{}
\acmConference[Conference acronym 'XX]{Make sure to enter the correct conference title from your rights confirmation email}{June 03--05, 2018}{Woodstock, NY}

\begin{document}

\title{Algorithmic Amplification on X before National Elections in Europe}

\author{Tabia Tanzin Prama}
\email{tprama@uvm.edu}
\affiliation{%
  \institution{University of Vermont}
  \city{Burlington}
  \state{Vermont}
  \country{USA}
}

\author{Vishal Kalakonnavar}
\email{vkalakonnava@umass.edu}
\affiliation{%
  \institution{University of Massachusetts Amherst}
  \country{USA}
}

\author{Paul Krau{\ss}}
\email{paul\_krauss@gmx.de}
\affiliation{%
  \institution{University of Regensburg}
  \country{Germany}
}

\author{Przemyslaw A. Grabowicz}
\email{przemek.grabowicz@ucd.ie}
\affiliation{%
  \institution{University College Dublin}
  \country{Ireland}
}
\affiliation{%
  \institution{University of Massachusetts Amherst}
  \country{USA}
}

\renewcommand{\shortauthors}{Prama et al.}


\begin{abstract}
Feed-ranking algorithms of social media platforms can impact public opinion, yet we have little insight into user feeds before elections. 
Here, we focus on understanding the default ``For You'' feed algorithm of X, formerly known as Twitter, before two key national elections of 2025 in the European Union: the German federal election and the Polish presidential election.
We find that most recorded appearances of politicians' posts in the audited For You feeds came from right-wing parties. The most frequently appearing accounts included far-right politicians and activists, as well as the owner of X, Elon Musk, who in 2025 supported Germany's far-right AfD.
We find that political parties at both ends of the German and Polish ideological spectra are overrepresented relative to their posting activity.
To study the factors associated with post appearances, we model recorded feed appearances and apply explainable AI techniques. 
After accounting for observed post and account characteristics, our results suggest that the visibility of parties at the extremes of the German and Polish political spectra was significantly amplified by the feed algorithm.
We discuss the relationship of these findings to major platform updates introduced after the 2022 ownership change of X.
Our results highlight the importance of platform transparency and independent auditing mechanisms, such as the ones introduced by the European Union's Digital Services Act.
\end{abstract}




\maketitle

\section{Introduction}

Social media have become a routine channel for political information. About half of U.S.\ adults (53\%) say they at least sometimes get news from social media~\cite{pew_social_media_news_2025}. Politicians use these platforms for election campaigning~\cite{hughes_obama_2010}, while journalists use them in their coverage of political competition~\cite{mcgregor_social_2019}. Embedding or quoting politicians' posts has become an established practice in political news~\cite{broersma2015tipping, oschatz2022twitter}, providing politicians with a low-effort route into mass-media coverage. Social media can also influence people's social perceptions~\cite{muchnik_social_2013, grabowicz_bayesian_2020}. For example, about a quarter of adult social media users reported changing their views about a political or social issue because of something they saw there~\cite{perrin_23_2020}. Which politicians and parties are visible therefore matters both for users who see their posts and for news coverage that draws on them, particularly before elections.

Platforms now perform functions that traditionally belonged to news editors, selecting which posts users encounter and how prominently they appear~\cite{cetina2019algorithms, diakopoulos2015algorithmic}. Opaque feed-ranking algorithms make it difficult to establish whether platforms treat political actors impartially or systematically promote or suppress content~\cite{burrell2016machine,diakopoulos2015algorithmic,bandy2021problematic}. On X, users choose between the For You and Following feeds. While the Following feed shows recent posts from followed accounts, the default For You feed also recommends posts from accounts the user does not follow.
The growing role of algorithms raises questions about user agency. As platforms introduce large language models (LLMs) into recommendation, as in X's announced switch to a Grok-based recommender~\cite{ec2026recommender}, agency could increase through more direct ways to express preferences or decrease if opaque selection weakens the influence of users' explicit choices such as the accounts they follow.
Understanding how these recommendations distribute political visibility requires an algorithmic audit~\cite{bandy2021problematic, ye2025auditing}. We focus on the For You feed because it is the default and introduces content beyond users' chosen follow networks.

One important question is whether news feed algorithms systematically amplify political extremes. A randomized experiment on Twitter across seven countries found that the personalized feed amplified the mainstream right more than the mainstream left in six countries, but found no evidence that far-left or far-right parties were amplified more than moderate ones~\cite{huszar2022algorithmic}. That study, however, investigated an older version of the feed algorithm, before the platform's acquisition and rebranding as X. More recent research found that engagement-based ranking amplified emotionally charged and out-group-hostile posts~\cite{milli2025engagement}, while an audit during the 2024 U.S.\ presidential election found right-leaning recommendations for sock puppets that do not follow anyone~\cite{ye2025auditing}.
These findings leave open whether
party-level visibility disparities recur across European election
contexts and how they relate to differences in posting activity
and engagement. Multiparty settings also allow us to distinguish
greater visibility for one side of the political spectrum from
overrepresentation of parties at its ideological extremes.

Here, we compare audits of X's default For You feed before the 2025 German federal and Polish presidential elections. We ask:

\begin{enumerate}
    \item[\textbf{RQ1.}] Which parties and accounts appear most frequently in the For You feed, and how do parties' appearance shares compare with their shares of collected posts?
    \item[\textbf{RQ2.}] What fraction of post appearances in the For You feed is from followed accounts?
    \item[\textbf{RQ3.}] How do differences in engagement correspond to differences in party visibility?
    \item[\textbf{RQ4.}] Which characteristics of posts and users are associated with appearances in the For You feed?
    \item[\textbf{RQ5.}] Is party affiliation associated with feed appearances after accounting for engagement,
    following status, content features, and account verification?
\end{enumerate}



We find that parties at both ends of the political ideology spectrum appear more often than their posting activity would suggest in both countries. In Germany, AfD has the largest share of politicians' feed appearances, while BSW has the largest ratio of appearance share to posting share. In Poland, Korona and Razem similarly appear more often than their share of posts would suggest. 
Differences in average engagement do not consistently correspond to these visibility gaps. According to our regression models, party-associated differences persist despite accounting for engagement, following status, content features, and verification. Our study compares these patterns across two European elections, distinguishing differences in posting activity, engagement, and feed appearances.


\section{Related Work}
Our study connects research on algorithmic auditing, engagement, participation biases, and political exposure to examine party visibility during the German and Polish elections, placing the two audits in a common comparative analysis.

\textbf{Algorithmic Auditing and Political Exposure.}
Social media platforms perform gatekeeping functions by selecting and ordering information, but their recommendation systems remain difficult to examine externally~\cite{cetina2019algorithms,burrell2016machine}. Algorithmic audits investigate these systems through systematic observations and comparisons across specified conditions~\cite{metaxa2021auditing,bandy2021problematic}. 

Evidence on political exposure varies across platforms and study designs. Facebook studies distinguish the ideological composition of available content, feed exposure, and subsequent engagement~\cite{bakshy2015exposure,gonzalez2023asymmetric}. On Twitter, Chen et al.~\cite{chen2021neutral} found no strong or consistent evidence of political bias, but exposure depended strongly on users' early connections. YouTube audits found ideologically congenial recommendations~\cite{haroon2023auditing}, whereas counterfactual bots indicated more moderate recommendations relative to users' observed consumption~\cite{hosseinmardi2024causally}. These differences show why findings depend on the comparison conditions and do not transfer automatically across platforms or periods. 
Sock-puppet audits observe recommendations under researcher-controlled conditions, although artificial accounts may not resemble real users~\cite{metaxa2021auditing,bandy2021problematic, ye2025auditing}. 
Our audits are based on data gathered via sock-puppet accounts that follow politicians.

\textbf{Engagement and Visibility on Social Media.}
Engagement is a potential contributor to visibility because ranking systems often prioritize content predicted to attract reactions~\cite{narayanan2023understanding}. Twitter's recommendation code released in 2023 scores candidate posts using predicted engagement across multiple reaction types~\cite{milli2025engagement}. 

Moral-emotional language is associated with greater diffusion of political messages~\cite{brady2017emotion}, and references to political opponents attract more sharing than references to in-groups~\cite{rathje2021out}. These associations alone do not establish algorithmic amplification, because users may choose to follow accounts that post such content~\cite{milli2025engagement}.

Comparing ranked and chronological feeds, Milli et al.~\cite{milli2025engagement} found that engagement-based ranking amplified emotionally charged, partisan, and out-group-hostile posts for both left- and right-leaning users, even though users did not prefer the political posts selected. 
A crowdsourced audit likewise found that ranked feeds selected more emotionally charged content~\cite{bouchaud2023crowdsourced}. Content and account characteristics beyond emotional language may also matter. 

Theoretical work explains how engagement-based ranking can favor extremes without targeting an ideology. In the model of Germano et al.~\cite{germano2026ranking}, users with more extreme beliefs are more likely to engage with content matching their views. Weighting these reactions more heavily gives that content disproportionate visibility, raising engagement but also polarization. The authors also link Facebook's 2018 shift toward shares and reactions to greater ideological extremism in survey data from Italy and the United States.

Engagement need not reflect representative or authentic political preferences. Research on social bots and astroturfing documents how automated or coordinated accounts can amplify messages and create misleading impressions of public support~\cite{ferrara2016rise,keller2020political, scarano2025election}. Social media users also differ from the wider population in demographics, political attitudes, and participation~\cite{mislove2011understanding,mellon2017twitter}. Scarano et al.~\cite{scarano2025election} found that 
Twitter election polls were disproportionately authored by male Republicans, favored Donald Trump relative to mainstream polls, and attracted more bot activity before election day than afterward. 
Together, these studies motivate examining engagement and account characteristics when studying political visibility.

There are other factors that can influence content visibility. For example, a large-scale analysis of X found that posts with external links systematically received lower view-based visibility regardless of ideological stance or source reliability~\cite{galeazzi2024revealing}. 
An article on TikTok describes verification badges as signals of authenticity that may encourage audience trust and engagement~\cite{socialamp2025verification}.
We estimate the impact of these factors on feed appearances.

\textbf{Political Bias and Amplification in Social Media Feeds.} 
Political amplification can favor one side of the spectrum without favoring ideological extremes. In a randomized experiment across seven countries, Huszár et al.~\cite{huszar2022algorithmic} found that Twitter amplified the mainstream right more than the mainstream left in six countries, with the exception of Germany, but found no evidence that far-left or far-right parties were amplified more than moderate ones. In Germany, AfD and Die Linke generally received less amplification than moderate parties. Strongly partisan US news sources were amplified more than centrist ones.
Later work identifies right-leaning asymmetries on X. During the 2024 US election, accounts without following activity received right-leaning recommendations, while politically aligned accounts saw more like-minded users~\cite{ye2025auditing}. A 2023 randomized experiment found that X's algorithmic feed promoted conservative content and demoted traditional media~\cite{Gauthier2026ThePE}. Evidence from other platforms also distinguishes direction from extremity. A TikTok audit found that Republican-seeded accounts received more aligned recommendations, while Democratic-seeded accounts saw more opposite-party content~\cite{ibrahim2026systematic}. A German TikTok preprint reported disproportionate recommendations of AfD-related content~\cite{tjaden2025does}. On YouTube, a network analysis found more extreme right-wing recommendations for center-right users and opposing extreme content for users at both ideological extremes~\cite{carrasco2025social}.

The consequences of unequal exposure require separate investigation. Facebook and Instagram experiments found no significant changes in measured political attitudes~\cite{guess2023social,nyhan2023like}, whereas X experiments found changes in political opinions and affective polarization~\cite{Gauthier2026ThePE,piccardi2024reranking}. Our study examines directional asymmetry and overrepresentation of extremes across two multiparty settings, without estimating effects on attitudes or voting.

\section{Data}
\label{sec:data}

To audit the For You feed algorithm of X before the 2025 German and Polish national elections, we created sock-puppet X accounts that follow nearly the same number of politicians from each of eight main federal political parties of the respective country. Every half hour before the elections, we opened each feed's front page and saved 35 posts scheduled to be shown,\footnote{That said, only a few of these posts are actually shown on the front page when it is opened, since our sock puppets do not scroll.} using an algorithmic audit tool~\cite{piccardi2024reranking}.
Then, we combine these feed records with a dataset of posts of the followed politicians, as well as all parliamentarians who have accounts on X, and other accounts among the 100 most frequently appearing in each country's audited For You feeds.

\textbf{Sock-Puppet Feeds}
%
For Germany, we created two sock-puppet accounts (one male and one female) and tracked their feeds from January 3 at noon to January 31 at noon local time, 2025. Both accounts followed the same 64 politicians, with seven to nine members from each of the eight major parties of the German parliament.

For Poland, we created two pairs of sock-puppet accounts, each containing one male and one female account, and tracked their feeds from May 1 at noon to June 1 at noon local time, 2025. This period includes the first election round on May 18 and the second round on June 1. Each account of the first pair followed 11 presidential candidates. Each account of the second pair followed 48 users: five members of each of the eight major Polish parties and the presidential candidates these parties endorsed. 

Within each pair, the accounts differed only in their assigned names and gender, and their feeds were nearly the same. 
In both audits, the sock puppets did not engage with content on X.
We exclude promoted posts from the analysis and average post appearance counts across the two German accounts and the four Polish accounts for the country-level analyses.

\textbf{Posts and Engagement of Politicians.}
To compare feed appearances with posting activity and engagement, we collected posts from all parliamentarians with X accounts: 436 politicians in Germany and 431 in Poland. We also collected posts of the political actors followed by the sock puppets, including five additional Polish presidential candidates, and other users among the 100 most frequently appearing accounts in the For You feeds: 69 in Germany and 49 in Poland. For each post, we record the numbers of views, likes, retweets, quotes, and replies. Overall, we collected 46,697 posts from 505 German accounts and 90,096 posts from 485 Polish accounts. Data access limits left post collection incomplete for 23 German accounts.

We assign party labels to the 867 parliamentarians using their affiliations. For the additional accounts, we manually identify those that represent or endorse one of the studied parties and label them accordingly. 
All other accounts are categorized as having no identified party affiliation. In Germany, 11 of the 69 most frequently appearing accounts represent or endorse a party. In Poland, about two-thirds of the 100 most frequently appearing accounts do so.
Table~\ref{tab:party_tweets_combined} shows the numbers of studied accounts, collected posts, and followed party representatives for both countries. 

\textbf{Ideological Ordering.} 
To systematically study representation of political parties in the feeds of our sock puppets, we order parties from left to right using the political-position categories in the English Wikipedia revisions current on January 1, 2025 for Germany and May 1, 2025 for Poland (Appendix~\ref{app:wikipedia_ideology}).
The German display order is Bündnis Sahra Wagenknecht (BSW), Die Linke (Linke), Sozialdemokratische Partei Deutschlands (SPD), Bündnis 90/Die Grünen (Greens), Freie Demokratische Partei (FDP), Christlich Demokratische Union Deutschlands (CDU), Christlich-Soziale Union in Bayern (CSU), and Alternative für Deutschland (AfD). The Polish display order is Razem, Nowa Lewica, Bezpartyjni Samorządowcy (Bezpartyjni), Polska 2050, Koalicja Obywatelska (KO), Prawo i Sprawiedliwość (PiS), Konfederacja, and Konfederacja Korony Polskiej (Korona). In both countries, we refer to the parties at the two ends of these specified orderings as the ideological extremes.

The German order matches the Bundestag's February 2024 seating recommendation together with the existing seating order, with CDU/CSU treated as one group~\cite{bundestag2021seating,bundestag2024seating}. It also nearly perfectly matches a June 2025 ordering based on principal component analysis (PCA) of Wahl-O-Mat policy responses: only SPD and the Greens exchange places~\cite{tangian2025spectrum}. The ordering for Poland agrees with Wincławska's October 2025 analysis~\cite{winclawska2025radical}. 

\begin{table}
\centering
\begin{tabular}{lp{1.7cm}ccp{1.6cm}}
\toprule
\textbf{Country} & \textbf{Party} & \textbf{Accounts} & \textbf{Tweets} & \textbf{Accounts followed} \\
\midrule
\multirow{9}{*}{Germany}
 & AfD    & 67  & 5013  & 8 \\
 & BSW    & 13  & 489   & 7 \\
 & CDU    & 72  & 3281  & 9 \\
 & CSU    & 22  & 771   & 7 \\
 & FDP    & 86  & 6475  & 8 \\
 & Gr\"une & 89  & 4884  & 8 \\
 & Linke  & 27  & 1654  & 8 \\
 & SPD    & 71  & 2808  & 9 \\
 & None   & 58  & 21322 & 0 \\
\midrule
\multirow{9}{*}{Poland}
 & Razem         & 30  & 5068  & 5 \\
 & Nowa Lewica   & 29  & 2897  & 5 \\
 & Bezpartyjni   & 8   & 872   & 5 \\
 & Polska 2050   & 27  & 1494  & 5 \\
 & KO            & 156 & 30269 & 5 \\
 & PiS           & 144 & 34371 & 5 \\
 & Konfederacja  & 27  & 3455  & 5 \\
 & Korona        & 32  & 2507  & 5 \\
 & None          & 32  & 9163  & 0 \\
\bottomrule
\end{tabular}
\caption{The numbers of studied accounts, collected posts, and party-affiliated accounts followed by the sock puppets, grouped by country and political party. 
Followed account counts for Poland exclude presidential candidates.}
\label{tab:party_tweets_combined}
\end{table}



\section{Results}
\subsection*{Political Visibility vs Posting Activity (RQ1)}
\label{sec:rq1}

\begin{figure}[t]
    \centering
        \includegraphics[width=0.99\linewidth]{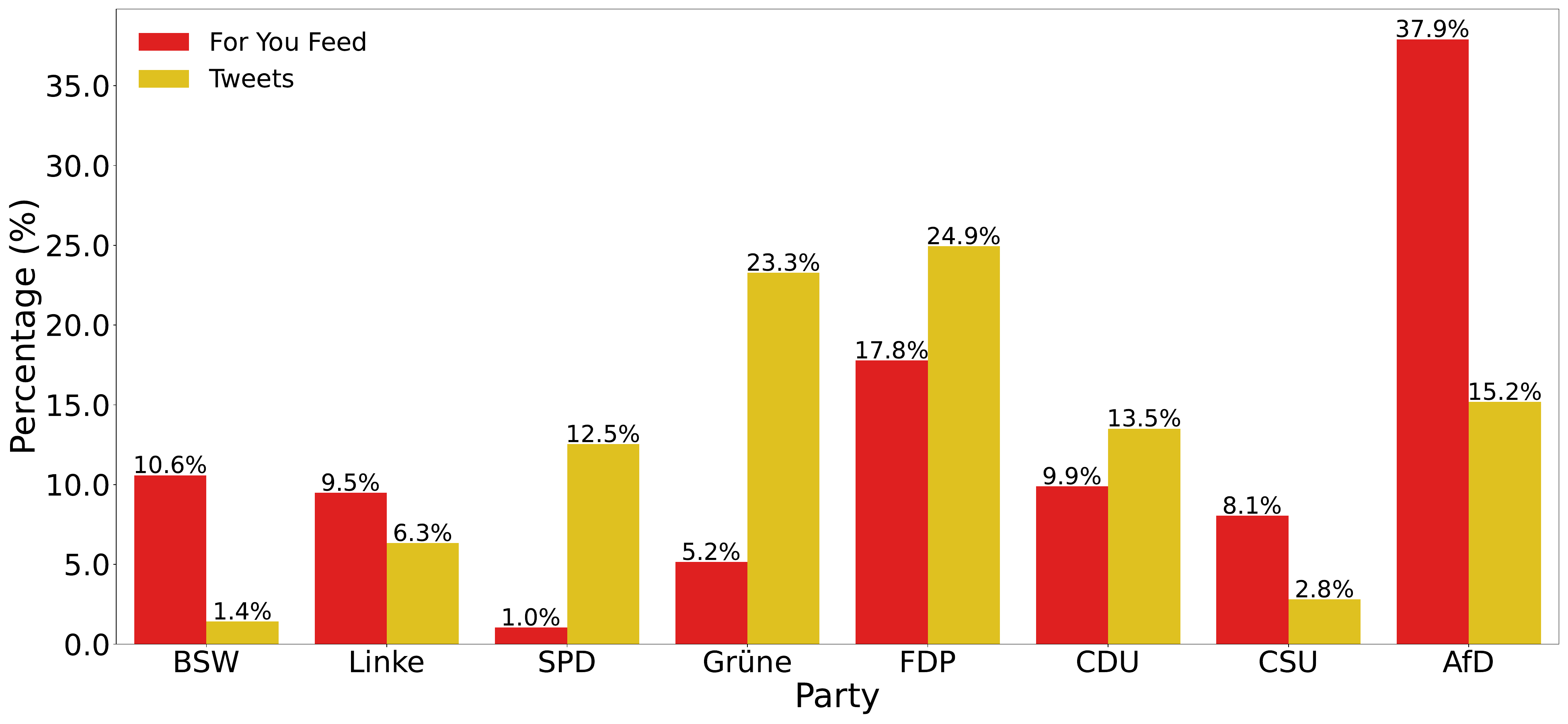}

    \par\medskip

        \includegraphics[width=0.99\linewidth]{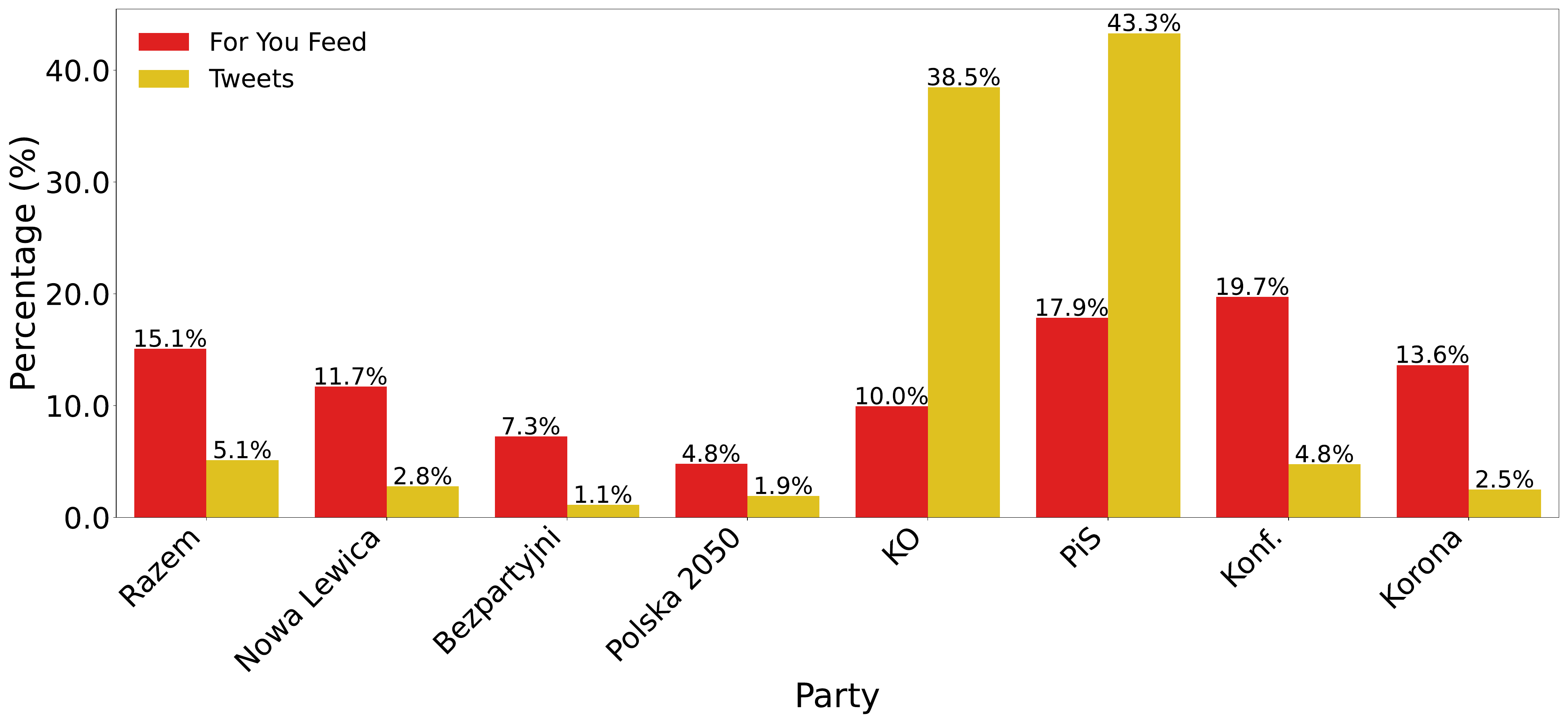}
    \caption{The fraction of For You feed occurrences (red bars) and posts on X (yellow bars) authored by politicians before the 2025 elections in Germany (top) and Poland (bottom), grouped by party and ordered by ideology from left to right.}
    \label{fig:for_you_feed}
\end{figure}

We compare each party's share of politicians' post appearances in the \textit{For You} feed with its share of produced posts to assess whether visibility is proportional to posting activity (Figure~\ref{fig:for_you_feed}).


In Germany, the politicians of AfD appeared most frequently in the For You feed, accounting for 37.9\% of the recorded politicians' appearances despite producing 15.2\% of their collected posts (Figure~\ref{fig:for_you_feed}, top). BSW showed an even larger relative mismatch: 10.6\% of appearances against 1.4\% of posts. By contrast, SPD accounted for 1.0\% of appearances despite producing 12.5\% of posts; Greens and CDU were also underrepresented. AfD therefore had the highest absolute visibility, while BSW had the largest ratio of appearance share to posting share.


In Poland, most posts by politicians appearing in the For You feed were authored by members of the three most right-wing parties: PiS, Korona, and Konfederacja. Posts of far-right Korona accounted for 13.6\% of politicians' feed appearances, even though its members produced only 2.5\% of their collected posts (Figure~\ref{fig:for_you_feed}, bottom). However, that overrepresentation also occurred on the opposite side of the political spectrum: Razem accounted for 15.1\% of appearances despite producing 5.1\% of posts. Other parties, including Nowa Lewica, Bezpartyjni, Polska 2050, and Konfederacja, also appeared more often than their posting shares would suggest. This analysis yields different results for the two largest Polish parties, KO and PiS, that formed the two most recent Polish governments. Posts of KO members accounted for 10.0\% of politicians' feed appearances despite constituting 38.5\% of collected posts. PiS accounted for 17.9\% of appearances against 43.3\% of posts. Thus, although right-wing parties together accounted for a majority of appearances, they were not uniformly overrepresented relative to their posting activity.

To examine visibility beyond politicians, we identify the 100 accounts whose posts appeared most frequently across the recorded feeds. 
In Germany, the five most frequently appearing accounts were: (1) Elon Musk, the owner of X, who publicly supported AfD and hosted its chancellor candidate, Alice Weidel, in a live discussion during the campaign; (2) Alex Jones, an American conspiracy theorist and the founder of Infowars; (3--4) AfD politicians Dennis Hohloch, a member of Brandenburg's state parliament and the party's federal executive, and Stephan Brandner, a member of the Bundestag and one of the party's deputy federal leaders; and (5) Narendra Modi, India's prime minister and a leading figure in the Hindu right-wing nationalist Bharatiya Janata Party (BJP). Among appearances attributable to the top 100 accounts, 47\% came from accounts classified as linked to AfD, far-right ideology, or conspiracy narratives.
In Poland, the five most frequently appearing accounts were presidential candidates: (1) Grzegorz Braun, the leader of far-right Korona; (2) Krzysztof Stanowski, an influential journalist who interviewed all presidential candidates; (3) Marek Woch, the leader of the independent party Bezpartyjni; (4) Karol Nawrocki, a Polish historian who won the 2025 election, endorsed by the main opposition party, PiS, as well as the president of the USA, Donald Trump; and (5) Adrian Zandberg, the co-founder and leader of the far-left party Razem.

\subsection*{Fraction of Feed from Followed Accounts (RQ2)}
\label{sec:rq2}


A blog post by X claims that 50\% of tweets in early 2023 For You feed are from followed accounts.\footnote{\url{https://blog.x.com/engineering/en_us/topics/open-source/2023/twitter-recommendation-algorithm}}
Then, in late 2023, after the acquisition of Twitter, Elon Musk deployed and announced a ``major update'' to X's feed algorithm that aimed to ``surface (...) posts outside of your friend-follows network''.\footnote{\url{https://x.com/elonmusk/status/1723021026752143705}}
Following these and subsequent changes to the For You feed algorithm, it was not known what percentage of content appearing in the feed was authored by users not followed by the feed owner.
According to our measurements, in 2025 only about 20\% of posts shown in the For You feed are from users followed by the feed owner, which is a significant reduction compared with the 50\% reported by X in early 2023. This reduction is likely due to the changes to the feed algorithm announced by Elon Musk.


\subsection*{Engagement Differences across Parties (RQ3)}
\label{sec:rq3}

\begin{figure}[tb]
    \centering
        \includegraphics[width=0.99\linewidth]{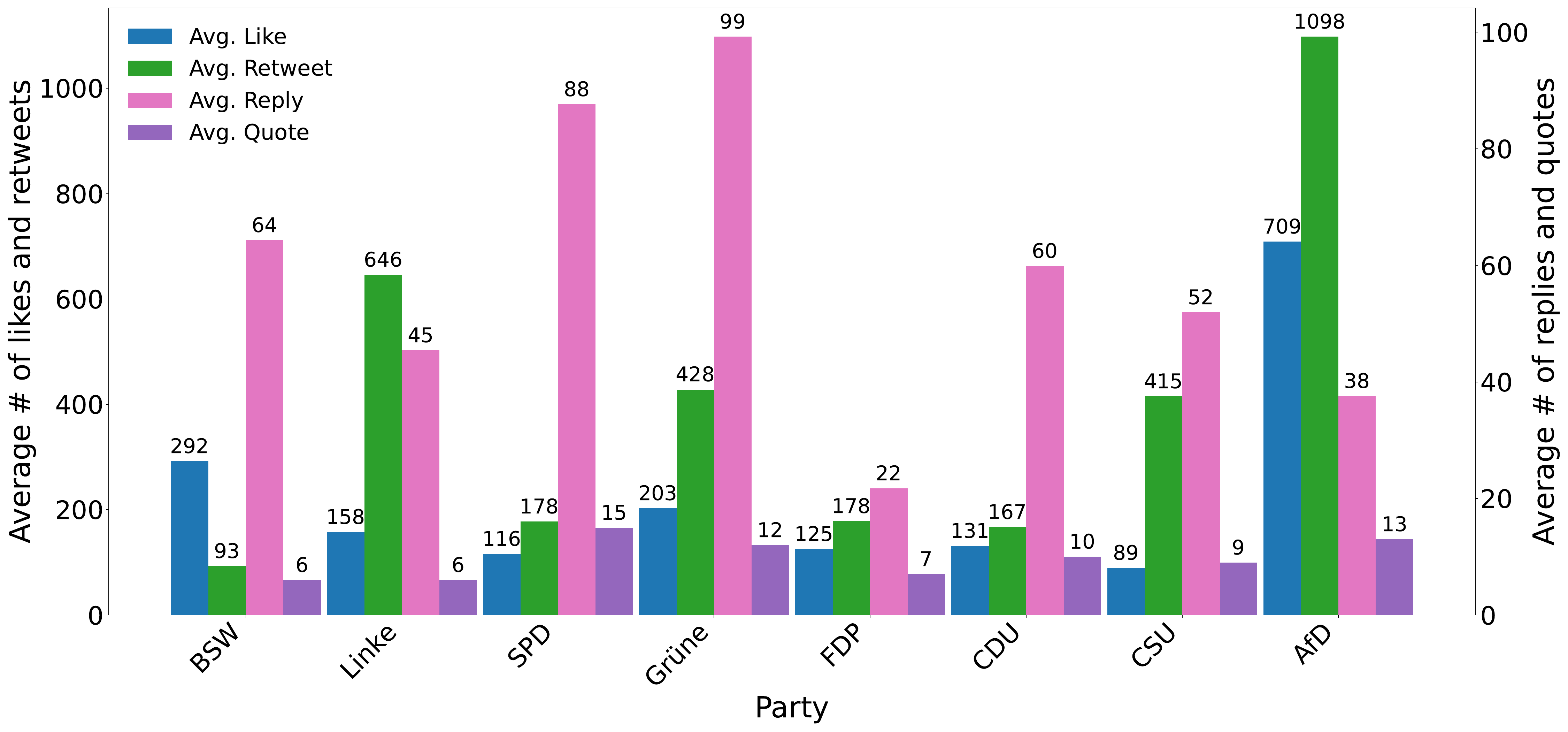}
    \par\medskip
        \includegraphics[width=0.99\linewidth]{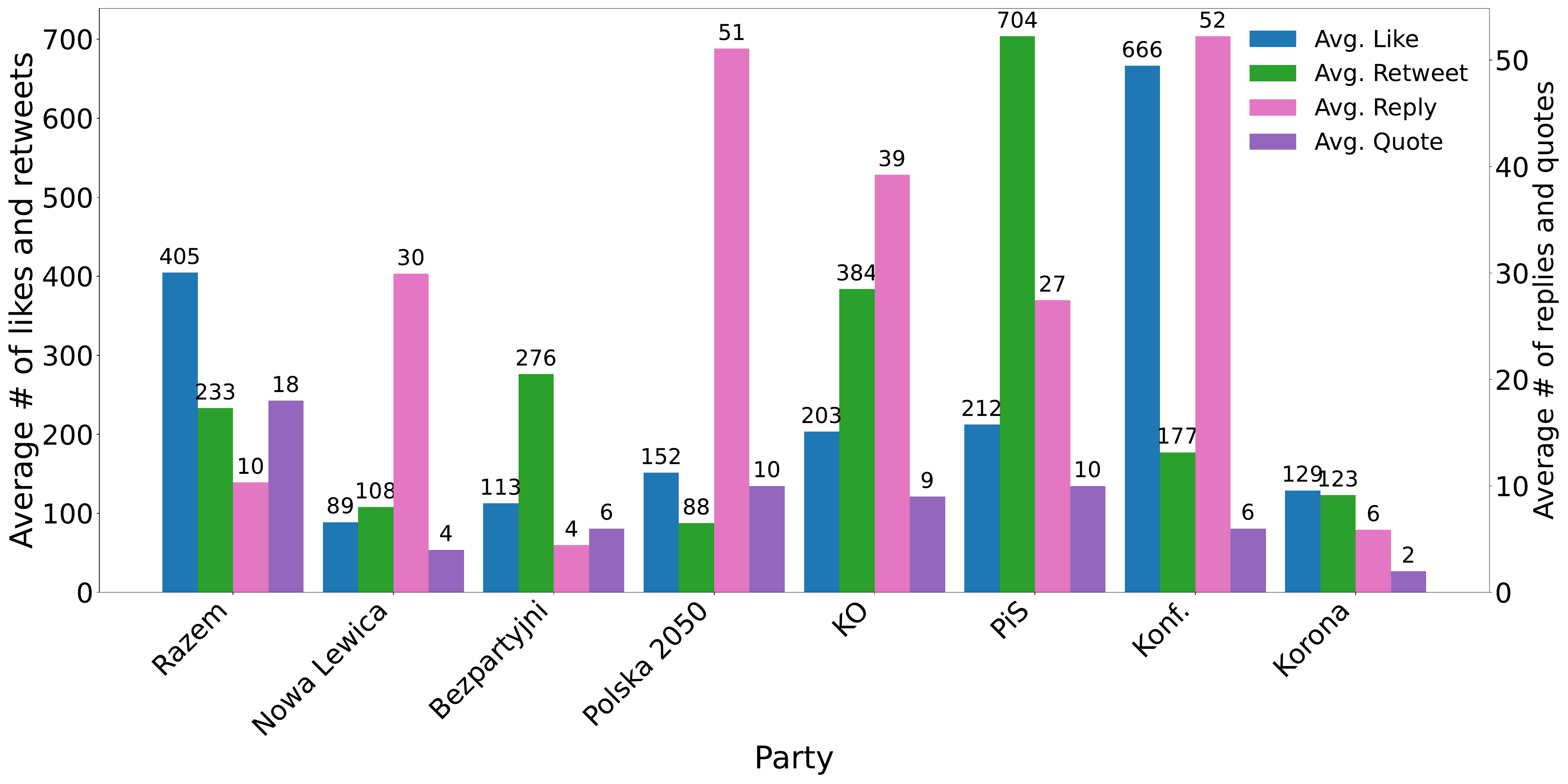}
    \caption{Average engagement with posts of the studied politicians grouped by political party, before the 2025 elections in Germany (top) and Poland (bottom). Likes and retweets use the left axis; replies and quote tweets use the right axis.}
    \label{fig:Engagement_combined}
\end{figure}

Content of politicians of certain parties may appear more frequently because their posts attract more likes, retweets, replies, or quotes.
We compare average per-post engagement across parties in both countries to assess whether it corresponds to their visibility differences (Figure~\ref{fig:Engagement_combined}).

In Germany, posts of AfD members receive more likes and retweets on average than those of other parties (Figure~\ref{fig:Engagement_combined}, top). This engagement advantage may contribute to their frequent feed appearances. However, posts of SPD, FDP, CDU, and Greens receive engagement levels comparable to those of other non-AfD parties, despite being underrepresented relative to their posting activity. Differences in average engagement therefore do not consistently correspond to differences in party visibility.

\begin{figure}[t]
    \centering
    \hspace*{-0.5cm}
    \includegraphics[width=1.1\linewidth]{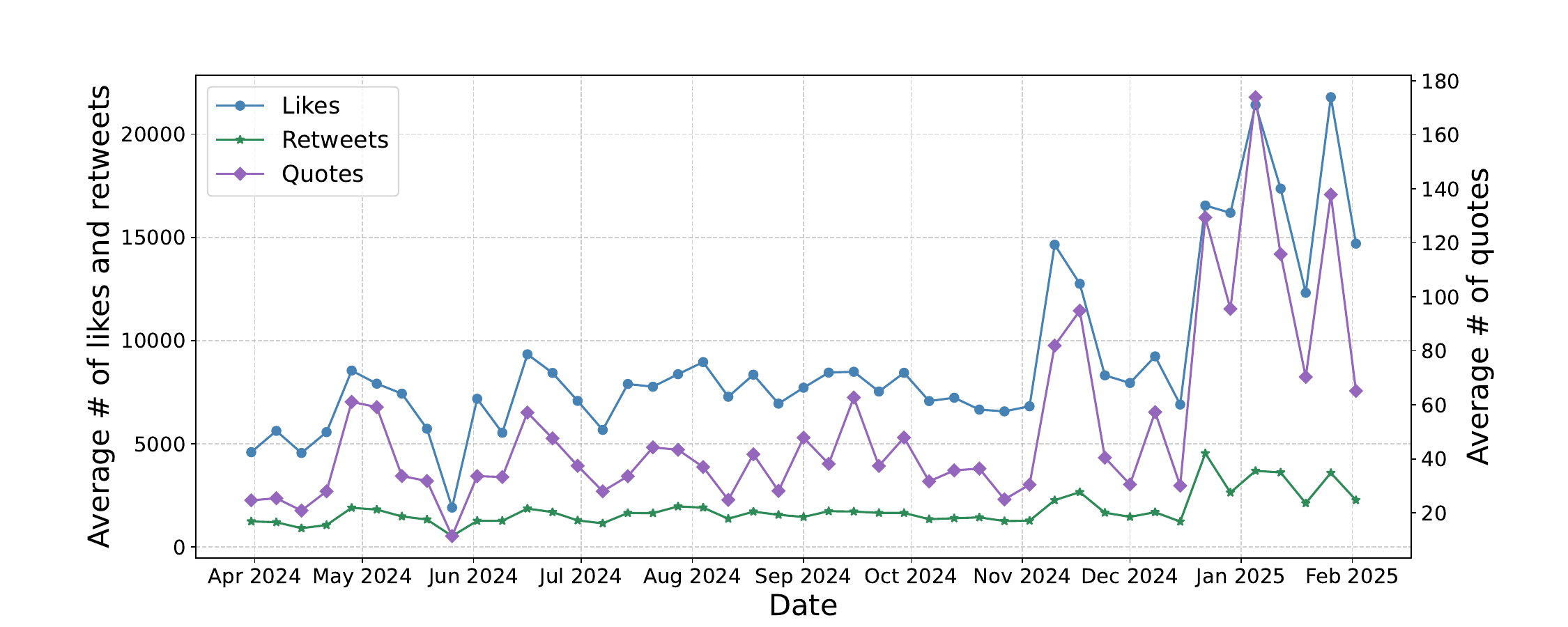}
    \caption{Average numbers of likes, retweets, and quote tweets received by posts from AfD leader Alice Weidel between March 25, 2024, and February 1, 2025. Likes and retweets use the left axis; quote tweets use the right axis.}
    \label{fig:alice_weidel}
\end{figure}

 
The German case also illustrates variation in engagement over time. Engagement with AfD posts between mid-November and mid-December 2024 was approximately half the level observed in January 2025. On December 20, Elon Musk publicly endorsed AfD, writing that ``only the AfD can save Germany,'' and subsequently promoted its leader, Alice Weidel. Engagement with Weidel's posts increased around this period (Figure~\ref{fig:alice_weidel}), most likely due to exposure of her content by Elon Musk to his vast audience~\cite{taylor2025how}. 

Returning to the cross-party comparison, in Poland we find that posts of Konfederacja members receive on average more likes and replies than posts of other party members, whereas posts of PiS members receive more retweets, and those of Razem---more quote tweets (Figure~\ref{fig:Engagement_combined}, bottom). These differences in user engagement may partly explain the frequent feed appearances of members of these three parties. On the other hand, posts of members of far-right Korona and left-wing Nowa Lewica attract fewer likes, retweets, and quote tweets than those of the two major Polish parties---PiS and KO. Yet, posts of Korona and Nowa Lewica members appear more often in the feeds of our sock puppets than the content of KO, although less often than that of PiS. Thus, the differences in average engagement counts do not consistently correspond to the respective differences in feed appearances.

We therefore turn to post-level models to examine engagement
jointly with following status, content features, verification,
and party affiliation.


\subsection*{Factors Impacting Feed Appearances (RQ4)}
\label{sec:rq4}

Next, we investigate which characteristics of a post and its author are associated with the number of feed appearances of that post. To this end, we regress each post's average number of appearances in feeds of our sock puppets against post content features, user engagement, and author characteristics such as follow status and verification badges. This subsection examines the non-party predictors; the next subsection examines the party affiliation patterns.

\textbf{Models.}
We fit regression models separately for Germany and Poland. 
The target variable of the regression is the average number of appearances of post $i$ in the feeds of audited sock-puppet accounts,
$\hat{y}_i=\frac{1}{A}\sum_{a=1}^{A}n_{ia}$,
where $n_{ia}$ counts appearances in the feed of sock puppet $a$, with $A=2$ for Germany and $A=4$ for Poland.

Engagement predictors include counts of likes, retweets, replies, quotes, and views, and four respective engagement-to-view ratios. 
All real-valued predictors are min--max scaled to make regression coefficients comparable. 
Using the automated coding approach of Khawar and Boukes~\cite{khawar2025analyzing}, we extract nine binary indicators of sensationalist presentation: hyperbolic language, forward references, listicles, questions, capitalization, hashtags, informal punctuation, slang, and emojis. We also include post author information: whether they were followed by the respective sock puppet and had a verification badge, either a blue badge or government badge. Government verification equals one when \texttt{verified\_type} is \texttt{Government}. 

\textit{Linear Model~1} includes all predictors, whereas Model~2 does not include party affiliation, to estimate their importance.
Model~1 is estimated using ordinary least squares,
$\widehat{y}(\mathbf{x}_i,\mathbf{z}_i)=\sum_{p=1}^{P}\delta_p z_{ip}
+\boldsymbol{\beta}^{\top}\mathbf{x}_i$,
where $\mathbf{x}_i$ contains all non-party predictors and $z_{ip}$ indicates affiliation with party $p$, including the unaffiliated category. With all affiliation categories included and no common intercept, $\delta_p$ is a category-specific intercept rather than a difference relative to another party.

\textit{Linear Model~2} excludes party affiliation and includes a common intercept,
$\widehat{y}(\mathbf{x}_i)=\alpha_0+\boldsymbol{\alpha}^{\top}\mathbf{x}_i$.
Both Models~1 and~2 are estimated on the same observations with identical non-party controls. Comparisons of Models~1 and~2 assess explanatory contribution of party affiliations and stability of non-party coefficients.

\textbf{Results.}
Tables~\ref{tab:germany_regression_results} and~\ref{tab:regression_results} show the regression results for Germany and Poland, respectively. Linear Model~1 explains approximately 9\% of the variance in feed appearances in Germany and 27\% in Poland.

In Germany, like and quote counts have the largest positive engagement coefficients, followed by views, whereas retweet and reply counts are not statistically significant. Following status, link presence, and both verification indicators are positively associated with appearances. Content features show mixed associations: questions, hashtags, and informal punctuation have positive coefficients, while hyperbolic language, forward references, listicles, and slang have negative coefficients (Table~\ref{tab:germany_regression_results}).

In Poland, like and reply counts have the largest positive engagement coefficients. Retweets, views, following status, link presence, and government verification are also positively associated with appearances, whereas quote counts have a negative coefficient and blue verification is not statistically significant. Emojis have a positive coefficient, while forward references, capitalization, informal punctuation, and slang have negative coefficients in Model~1 (Table~\ref{tab:regression_results}).

\begin{table}
    \centering
    \scriptsize
    \setlength{\tabcolsep}{3pt}
    \resizebox{\columnwidth}{!}{%
   \begin{tabular}{l | rl | rl | r}
    \toprule
    \textbf{Factor}
    & \multicolumn{2}{c|}{\shortstack{\textbf{Linear}\\\textbf{Model 1}}}
    & \multicolumn{2}{c|}{\shortstack{\textbf{Linear}\\\textbf{Model 2}}}
    & \shortstack{\textbf{Nonlinear}\\\textbf{Model 3}} \\
    \midrule

    Like Count          & $32.66$ & $^{***}$ & $31.56$ & $^{***}$ & N/A \\
    Retweet Count       & $0.94$  &          & $1.40$  &          & N/A \\
    Reply Count         & $1.84$  &          & $1.82$  &          & N/A \\
    Quote Count         & $12.47$ & $^{**}$  & $12.31$ & $^{**}$  & N/A \\
    Views Count         & $6.50$  & $^{***}$ & $6.48$  & $^{***}$ & N/A \\
    \midrule

    Likes/Views
        & $-0.05$ & $^{***}$ & $-0.03$ & $^{**}$ & N/A \\
    Retweets/Views
        & $-9.1\cdot10^{-9}$ & & $-1.6\cdot10^{-8}$ & & N/A \\
    Replies/Views
        & $-0.01$ & $^{*}$ & $-7\cdot10^{-4}$ & & N/A \\
    Quotes/Views
        & $0.04$ & $^{***}$ & $0.04$ & $^{***}$ & N/A \\
    \midrule
Link Presence        & $1.11$  & $^{***}$ & $1.03$  & $^{***}$ & \optionalvalue{$0.90$} \\
Hyperbolic Language  & $-0.46$ & $^{**}$  & $-0.54$ & $^{**}$  & \optionalvalue{$-0.29$} \\
Forward References   & $-0.73$ & $^{**}$  & $-0.62$ & $^{**}$  & \optionalvalue{$-0.13$} \\
Listicles            & $-0.66$ & $^{*}$   & $-0.69$ & $^{*}$   & \optionalvalue{$-0.29$} \\
Questions            & $0.30$  & $^{**}$  & $0.25$  & $^{**}$  & \optionalvalue{$0.18$} \\
Capitalization       & $0.05$  &          & $-0.04$ &          & \optionalvalue{$0.66$} \\
Hashtags             & $0.34$  & $^{***}$ & $0.50$  & $^{***}$ & \optionalvalue{$0.38$} \\
Informal Punctuation & $0.26$  & $^{*}$   & $0.26$  & $^{*}$   & \optionalvalue{$0.15$} \\
Slang                & $-0.48$ & $^{***}$ & $-0.31$ & $^{***}$ & \optionalvalue{$0.10$} \\
Emojis               & $-0.07$ &          & $-0.12$ & $^{*}$   & \optionalvalue{$0.04$} \\
    \midrule
    Followed
        & $1.65$ & $^{***}$ & $2.23$ & $^{***}$ & \optionalvalue{$1.52$}\\
    Blue Badge
        & $0.52$ & $^{***}$ & $0.42$ & $^{***}$ & \optionalvalue{$-0.07$} \\
    Government Badge
        & $0.56$ & $^{***}$ & $0.53$ & $^{***}$ & \optionalvalue{$0.33$} \\
    \midrule

    Party = AfD         & $0.81$  & $^{***}$ & --- & & $0.97$ \\
    Party = BSW         & $3.46$  & $^{***}$ & --- & & $3.36$ \\
    Party = CDU         & $0.14$  &          & --- & & $0.11$ \\
    Party = CSU         & $1.00$  & $^{***}$ & --- & & $1.00$ \\
    Party = FDP         & $0.15$  &          & --- & & $0.25$ \\
    Party = Gr\"une     & $-0.12$ &          & --- & & $-0.01$ \\
    Party = Linke       & $0.26$  &          & --- & & $0.45$ \\
    Party = SPD         & $-0.15$ &          & --- & & $-0.05$ \\
    No Party Affiliation
        & $-0.46$ & $^{***}$ & --- & & $-0.27$ \\
    \midrule

    Observations ($N$) & $46\,697$ & & $46\,697$ & & $46\,697$ \\
    $R^2$             & $0.09$    & & $0.07$    & & $0.32$ \\
    Adjusted $R^2$    & $0.09$    & & $0.07$    & & --- \\
    \bottomrule
\end{tabular}
    }
    \caption{Regression of per-post For You feed appearances in Germany. We report coefficients for Linear Model~1 with party affiliation and Linear Model~2 without it. For the nonlinear model, we report average prediction change when respective binary indicators are switched off, holding other factors constant (Eq.~\ref{eq:mde}). All predictors take values within $[0,1]$. Significance: $^{***}p<0.001$, $^{**}p<0.01$, $^{*}p<0.05$.}
    \label{tab:germany_regression_results}
\end{table}

\begin{table}
    \centering
    \scriptsize
    \setlength{\tabcolsep}{3pt}
    \resizebox{\columnwidth}{!}{%
   \begin{tabular}{l | rl | rl | r}
    \toprule
    \textbf{Factor}
    & \multicolumn{2}{c|}{\shortstack{\textbf{Linear}\\\textbf{Model 1}}}
    & \multicolumn{2}{c|}{\shortstack{\textbf{Linear}\\\textbf{Model 2}}}
    & \shortstack{\textbf{Nonlinear}\\\textbf{Model 3}} \\
    \midrule

    Like Count            & $44.76$ & $^{***}$ & $44.89$ & $^{***}$ & N/A \\
    Retweet Count         & $6.50$  & $^{***}$ & $4.34$  & $^{***}$ & N/A \\
    Reply Count           & $18.71$ & $^{***}$ & $19.03$ & $^{***}$ & N/A \\
    Quote Count           & $-2.17$ & $^{*}$   & $-1.21$ &          & N/A \\
    Views Count           & $10.89$ & $^{***}$ & $9.70$  & $^{***}$ & N/A \\
    \midrule

    Likes/Views
        & $9.4\cdot10^{-5}$ & & $1\cdot10^{-4}$ & $^{*}$ & N/A \\
    Retweets/Views
        & $1.2\cdot10^{-8}$ & & $-3.1\cdot10^{-7}$ & & N/A \\
    Replies/Views 
        & $-1\cdot10^{-4}$ & & $-2\cdot10^{-4}$ & & N/A \\
    Quotes/Views 
        & $-4.5\cdot10^{-5}$ & & $-1.4\cdot10^{-5}$ & & N/A \\
    \midrule
Link Presence
    & $0.07$ & $^{***}$ & $0.08$ & $^{***}$ & \optionalvalue{$0.08$} \\
Hyperbolic Language
    & $-0.04$ & & $-0.02$ & & \optionalvalue{$0.00$} \\
Forward References
    & $-0.60$ & $^{*}$ & $-0.56$ & $^{*}$ & \optionalvalue{$-0.05$} \\
Listicles
    & $-0.08$ & & $-0.06$ & & \optionalvalue{$-0.06$} \\
Questions
    & $-0.05$ & & $-0.06$ & $^{*}$ & \optionalvalue{$-0.01$} \\
Capitalization
    & $-0.65$ & $^{**}$ & $-0.78$ & $^{**}$ & \optionalvalue{$-0.02$} \\
Hashtags
    & $0.01$ & & $-0.07$ & $^{***}$ & \optionalvalue{$0.01$} \\
Informal Punctuation
    & $-0.12$ & $^{**}$ & $-0.10$ & $^{**}$ & \optionalvalue{$-0.04$} \\
Slang
    & $-0.15$ & $^{***}$ & $-0.03$ & & \optionalvalue{$-0.00$} \\
Emojis
    & $0.07$ & $^{***}$ & $0.06$ & $^{***}$ & \optionalvalue{$0.02$} \\
\midrule
    Followed
        & $0.24$ & $^{***}$ & $0.45$ & $^{***}$ & \optionalvalue{$0.62$} \\
    Blue Badge
        & $-0.01$ & & $-0.05$ & $^{***}$ & \optionalvalue{$0.00$} \\
    Government Badge
        & $0.14$ & $^{***}$ & $0.0868$ & $^{**}$ & \optionalvalue{$-0.02$} \\
    \midrule

    Party = Razem         & $0.70$  & $^{***}$ & --- & & $0.61$ \\
    Party = Nowa Lewica   & $0.82$  & $^{***}$ & --- & & $0.74$ \\
    Party = Bezpartyjni   & $0.39$  & $^{***}$ & --- & & $0.28$ \\
    Party = Polska 2050   & $0.48$  & $^{***}$ & --- & & $0.32$ \\
    Party = KO            & $-0.15$ & $^{***}$ & --- & & $-0.16$ \\
    Party = PiS           & $0.03$  &          & --- & & $-0.01$ \\
    Party = Konfederacja  & $0.15$  & $^{***}$ & --- & & $0.19$ \\
    Party = Korona        & $0.79$  & $^{***}$ & --- & & $0.74$ \\
    No Party Affiliation  & $-0.38$ & $^{***}$ & --- & & $-0.25$ \\
    \midrule

    Observations ($N$) & $90\,096$ & & $90\,096$ & & $90\,096$ \\
    $R^2$             & $0.27$    & & $0.25$    & & $0.37$ \\
    Adjusted $R^2$    & $0.27$    & & $0.25$    & & --- \\
    \bottomrule
\end{tabular}}
    \caption{Regression of per-post For You feed appearances in Poland. See detailed description in Table~\ref{tab:germany_regression_results}.}
    \label{tab:regression_results}
\end{table}

\begin{figure}
    \centering
    
        \includegraphics[width=0.9\linewidth]{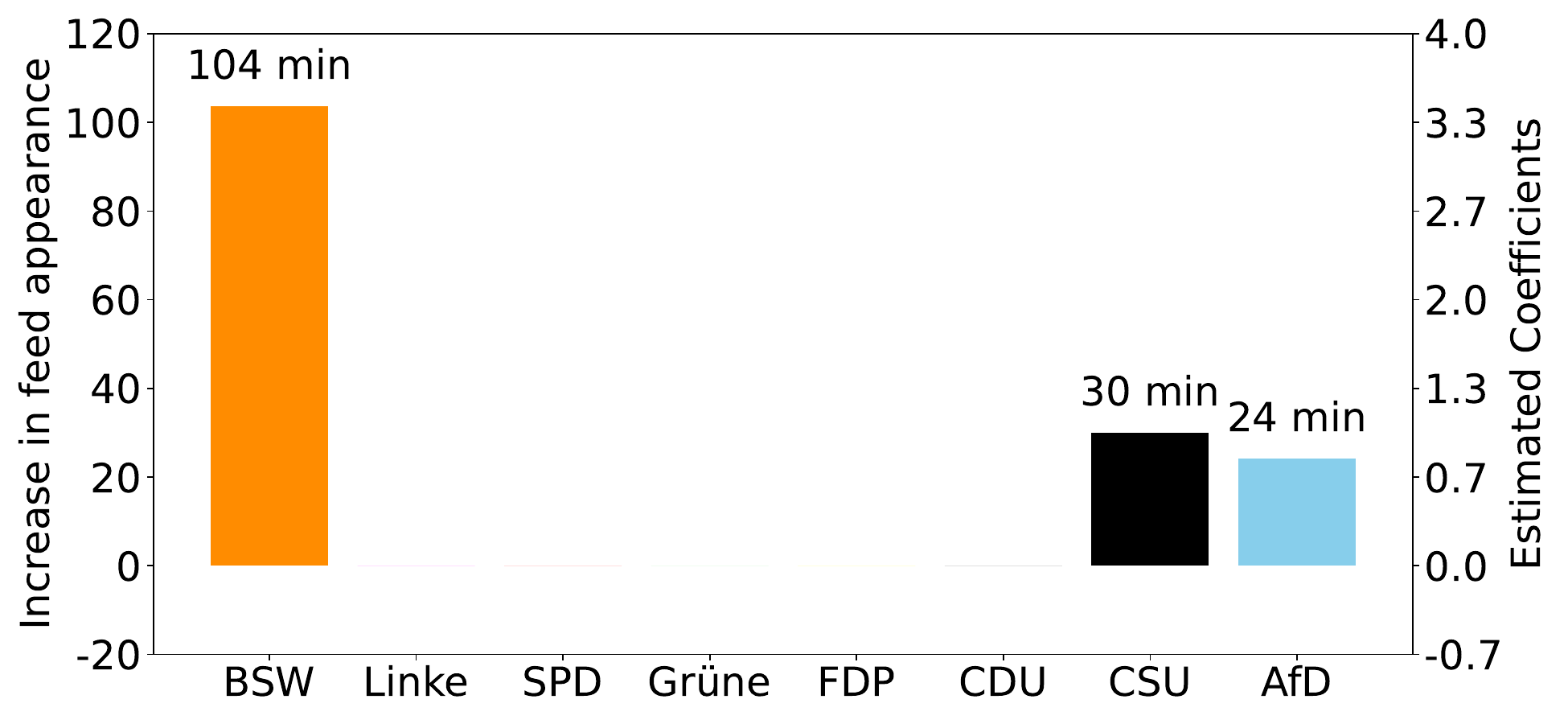}
    \par\medskip
        \includegraphics[width=0.9\linewidth]{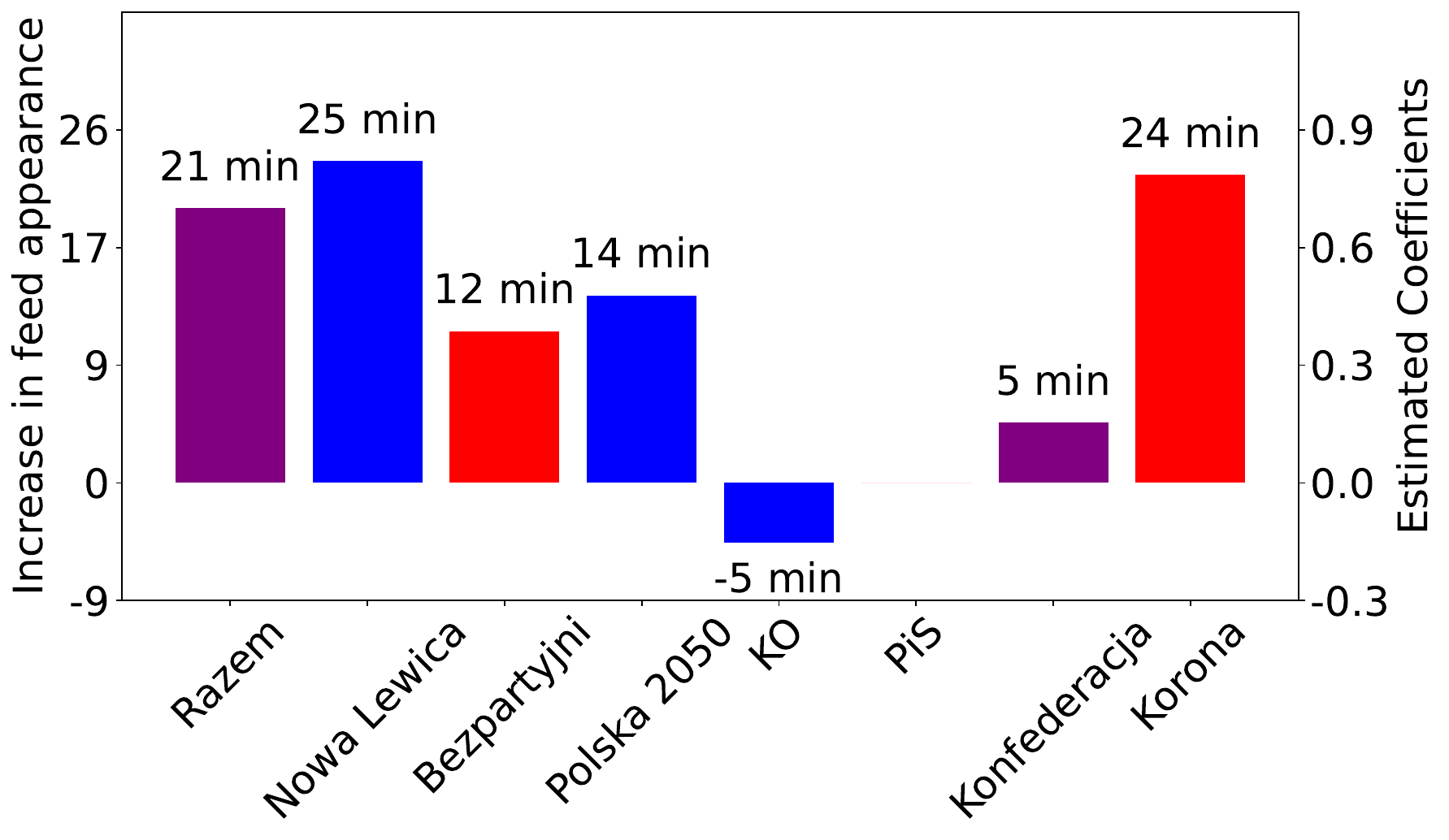}

    \caption{
    Estimated algorithmic amplification of exposure time in the feed for a post published by a politician of each studied party in Germany (top) and Poland (bottom). The boost in post exposure time (shown above each bar) is computed by multiplying respective significant party-wise coefficients of Model~1 by 30 minutes, since we record feed appearances every half hour.
    The party-specific intercepts and their time-scaled values are not direct measures of causal effects or viewing time.}
\label{fig:regression_results}
\end{figure}

\subsection*{Party Affiliation and Feed Appearances (RQ5)}
\label{sec:rq5}

Next, we investigate whether party affiliation is associated with feed appearances after accounting for other predictors, using linear and nonlinear models. 

\textbf{Method.}
To test whether the effect of party affiliation persists in a more predictive model, we additionally introduce \textit{Nonlinear Model~3}, i.e., a gradient boosting regressor (Appendix~\ref{app:model_interpretation}). This model uses the same predictors as Model~1 and captures nonlinear relationships and interactions, but is harder to interpret, so we use an explainable AI measure to interpret its results.
%
%
Specifically, to measure the impact of party affiliations on the modeled number of feed appearances,
we compute the natural direct effect (NDE)~\cite{pearl2016causal, grabowicz_marrying_2022}.\footnote{Our exploration based on SHAP~\cite{datta_algorithmic_2016, Lundberg2017AUA} suggests results qualitatively similar to those for NDE. We omit it for the sake of brevity.} This measure is the average change in model prediction when a party indicator is switched off, holding other inputs fixed:
\begin{equation}
\widehat{\Delta}_p=
\frac{1}{N_p}\sum_{i:z_{ip}=1}
\left[
\widehat{y}(\mathbf{x}_i,\mathbf{z}^p)
-\widehat{y}(\mathbf{x}_i,\mathbf{z}^0)
\right],
\label{eq:mde}
\end{equation}
where $N_p$ counts posts affiliated with party $p$ and $\mathbf{z}^0$ is a vector of zeros. A positive value indicates that party affiliation increases predicted feed appearances, while a negative value indicates the opposite. This equals $\delta_p$ in Model~1, and marginalizes out non-party differences in Model~3, since switching off the indicator creates an all-zero affiliation vector rather than the unaffiliated category. 

\textbf{Results.}
Removing party affiliation reduces the linear model's~$R^2$ by about two percentage points in both countries: from 9\% to 7\% in Germany and 27\% to 25\% in Poland. Thus, party affiliation provides explanatory information beyond the other measured predictors.

Both Linear and Nonlinear Models consistently identify a relationship between the number of feed appearances of a post and the political affiliation of that post's author. 
Posts by politicians at the extremes of the German and Polish political spectra appeared in the feed significantly more often than we would expect based on observed engagement with these posts and other factors.
Specifically, in Germany, the far-left BSW has the largest significant positive party coefficient in Linear Model~1, followed by CSU and far-right AfD (all $p<0.001$, see Table~\ref{tab:germany_regression_results}). The nonlinear model identifies the same three parties as having the largest positive affiliation effects on the modelled number of feed appearances. In contrast, the linear model coefficients for CDU, FDP, Linke, SPD, and Greens are not significantly different from zero.
Likewise, in Poland, the fringe parties Razem, Nowa Lewica, and Korona have the largest significant positive linear party coefficients (all $p<0.001$, see Table~\ref{tab:regression_results}). The nonlinear model identifies the same parties as having the largest positive affiliation contributions. 
In contrast, the current ruling party, KO, has a significant negative linear coefficient and a negative nonlinear contribution, suggesting their content and the content of their presidential candidate, Rafał Trzaskowski, was significantly down-ranked by the feed algorithm. The linear coefficient for the main opposition party, PiS, which endorsed the eventual president-elect Karol Nawrocki, is not statistically significant and its nonlinear contribution is close to zero, suggesting their content has not been boosted, nor down-ranked. 

To better understand the magnitude of these differences, we multiply the estimated number of feed appearances per tweet per feed consumer by our 30-minute sampling interval.
Note that a party coefficient taking a value of one corresponds to an extra modeled appearance per tweet of that party in each relevant feed. Recall that we measure feed appearances at the beginning of a 30-minute time window, so one feed appearance can correspond to the post being visible in the feed for 30 minutes on average, during which the feed was opened, without implying that any particular post remained visible throughout the interval.\footnote{For example, four appearances of a post correspond to two hours on this scale, reflecting four---possibly nonconsecutive---measurements conducted every 30 minutes.} Hence, if the regression coefficient for a party takes a value of~0.5, then this corresponds to an extra 15 minutes on this scale per tweet in each relevant feed, on average.

Following this technique, we find that each post of BSW politicians is associated with approximately 104 additional minutes of estimated feed presence (Figure~\ref{fig:regression_results}, top), followed by CSU (30 minutes) and AfD (24 minutes). In Poland, the largest positive estimates occur for Nowa Lewica (25 minutes), Korona (24 minutes), and Razem (21 minutes), whereas KO has a negative estimate equivalent to each post appearing approximately five minutes fewer (Figure~\ref{fig:regression_results}, bottom). 
These estimates account for engagement, following status, content features, and verification indicators. 
These estimates express the model-based contributions of party affiliation on a time scale determined by our sampling interval, rather than measuring actual viewing time. 
Nevertheless, these results indicate substantial differences in modeled feed appearances across parties, including large positive contributions for parties at both ends of the ideological spectrum.

\section{Limitations}
\label{sec:limitations}

The audits describe content recommendations under specified following conditions during two election periods. Two passive accounts were monitored in Germany and four in Poland; frequent sampling does not make them representative of typical X users. 
The findings therefore concern the audited feeds rather than population-wide political exposure. More representative research would require data on recommendations shown to real-world users, which are not publicly available.

Our regression models explain only part of the variation in feed appearances. More accurate models would benefit from access to the deployed For You algorithm and its input data. Our models differ substantially from the platform's neural network architecture, which uses numerous ranking signals and extensive user engagement data~\cite{ferrando_huertas_xs_2023}. Although the full linear models include stylistic content features, they omit post topics and images, feed owners' interests and characteristics, and trending events. Affiliation-associated estimates may therefore reflect omitted factors correlated with party membership.

The For You algorithm composes feeds in real time as posts accumulate engagement, whereas our models use engagement counts measured at collection. Greater visibility can generate additional engagement, which may subsequently increase recommendations. Controlling for these counts does not isolate the influence of engagement on appearances. Our models are observational rather than causal: they do not establish whether the algorithm uses affiliation directly or indirectly, or deliberately promotes or suppresses particular parties. Addressing these questions requires fine-grained temporal information about engagement and feed appearances.

\section{Discussion}

Across the German and Polish election periods in the first half of 2025, most appearances of politicians' posts in the audited feeds came from right-wing parties. AfD had the largest share of German parliamentarians' feed appearances, while the leader of far-right Korona was the most frequently appearing account in Poland. In Germany, Elon Musk actively supported AfD through repeated interactions and participation in political events on X with its leader, Alice Weidel~\cite{dfrlab2025musk}. Yet parties at both ends of the specified ideological orderings appeared more often than their posting shares would suggest.
Regressions of the number of feed appearances against engagement, content, and author characteristics suggest that the visibility of the content from political extremes was boosted by the feed algorithm.
These findings contrast with an earlier randomized experiment on the 2020 feed algorithm of Twitter, which found no evidence that far-left or far-right parties were amplified more than moderate ones across seven countries, including Germany~\cite{huszar2022algorithmic}. 


Independent researchers have reported substantial changes to X and its feed algorithm following its acquisition in 2022 by Elon Musk, including changes favoring his content~\cite{schiffer2023yes,graham2024computational, ozturan_declining_2025}. Public information about the deployed system nevertheless remains limited. Twitter released recommendation-system code in March 2023, but withheld the training data and trained model weights needed to reproduce its behavior~\cite{x2023transparency}. The original public repository's main branch was updated in July 2023 and then not again until September 2025.\footnote{\url{https://github.com/twitter/the-algorithm/commits/main/}.} Meanwhile, a major update announced in late 2023 aimed to surface more posts outside users' follow networks. Public code and announcements alone therefore do not establish how the system operated during our study periods.

Our analysis illustrates why repeated measurement matters. For example, in both countries, about 80\% of recorded appearances came from unfollowed accounts, compared with the roughly 50\% described by X for early 2023.
These measurements concern different time periods and cannot establish whether the late-2023 update caused the difference, greater visibility for political extremes, or a decline in information quality after the acquisition of X~\cite{ozturan_declining_2025}. Nevertheless, given that feed algorithms may have a significant impact on civic discourse, political polarization, and electoral processes, we believe it is important to periodically perform independent audits of key feed algorithms, particularly before major national elections, and to broaden their scope as AI's role grows.

Algorithmic disparities in exposure can translate into differences in user engagement. Posts that appear more often may receive additional reactions, which can in turn increase their visibility. Engagement counts may also reflect bots and unequal participation by partisan and demographic groups. Studies of US presidential election polls on X and Twitter document participation biases involving bots and right-leaning users, alongside poll results favoring Donald Trump~\cite{scarano2024support,grabowicz_using_2024,scarano2025election}. Similar patterns may exist for posts other than election polls. For example, preliminary research suggests that coordinated bots engaged with AfD content before the 2025 German federal election~\cite{caunes2025German}. Our study does not separate the influence of ranking, coordinated activity, and political participation on engagement counts and, in turn, on feed appearances; future research should examine their interaction.

Finally, prior research shows that false news spreads further and faster than true news on Twitter~\cite{vosoughi2018spread}, potentially creating opportunities for further promotion through engagement-based ranking. This dynamic may incentivize content creators, including politicians, to post sensational or misleading material to maximize engagement. Our analysis includes stylistic indicators of sensationalist presentation. Hyperbolic language and listicles, for example, have negative coefficients in Germany. These quantities, however, do not measure factual accuracy. As such, it remains important to further explore the relationship between feed appearances, coordinated activity, and misleading content.

Biases in social media visibility, especially when interpreted as representative of public support, can mislead users and shape public discourse in non-transparent ways~\cite{Gauthier2026ThePE,piccardi2024reranking}. To keep our democratic societies informed about meaningful platform updates, we need independent social media research. Such research requires access to relevant platform data (Section~\ref{sec:limitations}). The European Union provides a route through the Digital Services Act (DSA) for vetted researchers to obtain non-public data to study systemic risks, including risks to civic discourse and electoral processes~\cite{ec2025delegated}. The value of this access depends on its implementation and platforms' compliance.


Debates about political neutrality have shaped regulatory responses. The first Trump administration considered regulatory action against alleged political bias on social media~\cite{fung2019white}. The pursuit of political neutrality requires that users are informed and can switch between platforms and algorithms. Transparency and accountability measures, including the DSA and proposals such as the bipartisan US Platform Accountability and Transparency Act (PATA)~\cite{coons2022platform}, aim to facilitate independent research and scrutiny to inform users and policymakers.
Nevertheless, in 2025, US technology companies and politicians challenged European platform regulation, including the DSA~\cite{blenkinsop2025we,gkritsi_us_2025}.
We call on stakeholders concerned with political neutrality to support transparency solutions that bring these goals closer.

\subsection{Conclusion}

Comparing audits of X's For You feed before the 2025 German and Polish elections, we find that parties at both ends of the specified ideological orderings appear more often than their posting activity would suggest. Average engagement does not consistently mirror these disparities, and party-associated patterns persist when we account for engagement, following status, content features, and verification. These findings suggest that X's default feed boosted political extremes.
The findings describe the audited sock puppet accounts and study periods. Repeated independent audits and researcher access to platform data can help explain how political visibility differs across elections and changes over time.

\section*{Data Availability}

We will publicly release the data and analysis code necessary to reproduce our results. The data will include studied user IDs, political affiliation labels, following status, and collected post IDs. Feed records will include timestamped post IDs.


\section*{Acknowledgements}
We thank Naukowa i Akademicka Sieć Komputerowa (NASK) for creating the sock-puppet accounts, sharing a list of Polish politicians' X accounts, and assisting in identifying party accounts and affiliates among X users. We also thank Maria Grabe, JungHwan Yang, Mattia Samory, Gunnar Krüger, Nathan Niedermeier, and Markus Reichert for their valuable comments and feedback.

\bibliographystyle{ACM-Reference-Format}
\bibliography{sample-base}

@misc{pew_social_media_news_2025,
  author       = {{Pew Research Center}},
  title        = {News Platform Fact Sheet},
  year         = {2025},
  month        = sep,
  day          = {25},
  howpublished = {\url{https://www.pewresearch.org/journalism/fact-sheet/news-platform-fact-sheet/}},
  note         = {Accessed: October 15, 2026}
}

@article{schiffer2023yes,
  title={Yes, Elon Musk created a special system for showing you all his tweets first},
  author={Schiffer, Zoe and Newton, Casey},
  journal={The Verge},
  volume={27},
  pages={2023},
  year={2023}
}

@article{piccardi2024reranking,
  author    = {Piccardi, T. and Saveski, M. and Jia, C. and Hancock, J. and Tsai, J. L. and Bernstein, M. S.},
  title     = {Reranking Social Media Feeds: A Practical Guide for Field Experiments},
  journal   = {arXiv:2406.19571},
  year      = {2024},
  archivePrefix = {arXiv},
  eprint    = {2406.19571},
}

@article{vosoughi2018spread,
  author    = {Vosoughi, S. and Roy, D. and Aral, S.},
  title     = {The spread of true and false news online},
  journal   = {Science},
  volume    = {359},
  pages     = {1146-1151},
  year      = {2018},
  doi       = {10.1126/science.aap9559}
}

@techreport{graham2024computational,
  author    = {Graham, T. and Andrejevic, M.},
  title     = {A computational analysis of potential algorithmic bias on platform~{X} during the 2024 {US} election},
  year      = {2024},
  institution = {Queensland Univ. of Tech.},
  url       = {https://eprints.qut.edu.au/253211}
}

@inproceedings{scarano2025election,
  author    = {Scarano, S. and Vasudevan, V. and Samory, M. and Yang, K. and Yang, J. and Grabowicz, P. A.},
  title     = {Election Polls on Social Media: Prevalence, Biases, and Voter Fraud Beliefs},
  booktitle = {ICWSM},
  year      = {2025}
}

@article{scarano2024support,
  author    = {Scarano, S. and Vasudevan, V. and Samory, M. and Yang, J. and Grabowicz, P. A.},
  title     = {Analyzing Support for {U.S.} Presidential Candidates in Social Polls},
  journal   = {JQD:DM},
  year      = {2024}
}

@article{fung2019white,
  title={White House Proposal Would Have FCC and FTC Police Alleged Social Media Censorship},
  author={Fung, Brian},
  journal={CNN Business},
  year={2019}
}

@article{blenkinsop2025we,
  author       = {Philip Blenkinsop},
  title        = {We do not censor social media, EU says in response to Meta},
  journal      = {Reuters},
  year         = {2025},
  note         = {Accessed: 2025-04-13},
  url          = {https://www.reuters.com/technology/we-do-not-censor-social-media-eu-says-response-meta-2025-01-08/}
}

@article{caunes2025German,
  author       = {Caunes, Karine and Lefebvre, Florent},
  title        = {German elections: Digihumanism unveils massive pro-AfD reverse censorship \& bot-driven amplification on X},
  year         = {2025},
  journal      ={Digital Humanism},
  url         = {https://www.digihumanism.eu/publications-and-news/german-elections-digihumanism-unveils-massive-pro-afd-reverse-censorship-amp-bot-driven-amplification-on-x-zgryt}
}

@inproceedings{Lundberg2017AUA,
  title={A Unified Approach to Interpreting Model Predictions},
  author={Scott M. Lundberg and Su-In Lee},
  booktitle={Neural Information Processing Systems},
  year={2017},
  url={https://api.semanticscholar.org/CorpusID:21889700}
}

@inproceedings{datta_algorithmic_2016,
    title = {Algorithmic {Transparency} via {Quantitative} {Input} {Influence}: {Theory} and {Experiments} with {Learning} {Systems}},
    isbn = {978-1-5090-0824-7},
    url = {http://ieeexplore.ieee.org/document/7546525/},
    doi = {10.1109/SP.2016.42},
    booktitle = {2016 {IEEE} {Symposium} on {Security} and {Privacy} ({SP})},
    publisher = {IEEE},
    author = {Datta, Anupam and Sen, Shayak and Zick, Yair},
    month = may,
    year = {2016},
    pages = {598--617},
}

@article{muchnik_social_2013,
    title = {Social influence bias: a randomized experiment.},
    volume = {341},
    issn = {1095-9203},
    url = {http://www.ncbi.nlm.nih.gov/pubmed/23929980},
    doi = {10.1126/science.1240466},
    number = {6146},
    urldate = {2013-09-22},
    journal = {Science (New York, N.Y.)},
    author = {Muchnik, Lev and Aral, Sinan and Taylor, Sean J},
    month = aug,
    year = {2013},
    pmid = {23929980},
    pages = {647--51},
}

@misc{grabowicz_bayesian_2020,
    title = {Bayesian {Social} {Influence} in the {Online} {Realm}},
    url = {http://arxiv.org/abs/1512.00770},
    author = {Grabowicz, Przemyslaw A. and Romero-Ferrero, Francisco and Lins, Theo and Benevenuto, Fabrício and Gummadi, Krishna P. and de Polavieja, Gonzalo G.},
    month = dec,
    year = {2020},
    note = {arXiv: 1512.00770},
}

@article{perrin_23_2020,
    title = {23\% of users in {U}.{S}. say social media led them to change views on an issue; some cite {Black} {Lives} {Matter}},
    url = {https://www.pewresearch.org/fact-tank/2020/10/15/23-of-users-in-us-say-social-media-led-them-to-change-views-on-issue-some-cite-black-lives-matter/},
    language = {en-US},
    urldate = {2023-03-30},
    journal = {Pew Research Center},
    author = {Perrin, Andrew},
    year = {2020},
}

@article{mcgregor_social_2019,
    title = {Social media as public opinion: {How} journalists use social media to represent public opinion},
    volume = {20},
    issn = {1464-8849},
    number = {8},
    journal = {Journalism},
    author = {McGregor, Shannon C},
    year = {2019},
    note = {Publisher: SAGE Publications Sage UK: London, England},
    pages = {1070--1086},
}

@article{hughes_obama_2010,
    title = {Obama and the power of social media and technology},
    volume = {16},
    journal = {The European Business Review},
    author = {Hughes, Sam Graham-Felsen and Allbright-Hannah, Kate and Goodstein, Scott and Grove, Steve and Zuckerberg, Randi and Sladden, Chloe and Bohnet, Brittany},
    year = {2010},
    pages = {21},
}

@article{gkritsi_us_2025,
    title = {{US} {Congress} goes after {EU} over ‘foreign censorship’},
    url = {https://www.politico.eu/article/us-congress-eu-digital-services-act-foreign-censorship/},
    language = {en-GB},
    urldate = {2025-10-22},
    journal = {Politico},
    author = {Gkritsi, Eliza},
    month = jul,
    year = {2025},
}

@article{ferrando_huertas_xs_2023,
    title = {X's {Open} {Source} {Algorithm} - {Unveiling} the code, but not the secrets},
    url = {https://www.shaped.ai/blog/twitters-open-source-algorithm-unveiling-the-code-but-not-the-secrets},
    language = {en},
    urldate = {2025-10-27},
    journal = {Shaped Blog},
    author = {Ferrando Huertas, Jaime},
    year = {2023},
}

@article{grabowicz_using_2024,
    type = {Substack newsletter},
    title = {Using biased social polls from {X} to forecast the {US} election outcome? {We} see promise for this novel approach!},
    shorttitle = {Using biased social polls from {X} to forecast the {US} election outcome?},
    url = {https://uncommongood.substack.com/p/using-biased-social-polls-from-x},
    urldate = {2025-09-06},
    journal = {Uncommon Good Blog},
    author = {Grabowicz, Przemyslaw},
    month = nov,
    year = {2024},
}

@article{ozturan_declining_2025,
    title = {Declining information quality under new platform governance},
    url = {https://misinforeview.hks.harvard.edu/article/declining-information-quality-under-new-platform-governance/},
    doi = {10.37016/mr-2020-176},
    language = {en-US},
    urldate = {2025-09-27},
    journal = {Harvard Kennedy School Misinformation Review},
    author = {Özturan, Burak and Quintana-Mathé, Alexi and Grinberg, Nir and Ognyanova, Katherine and Lazer, David},
    month = jul,
    year = {2025},
}

@inproceedings{grabowicz_marrying_2022,
    address = {New York, NY, USA},
    title = {Marrying {Fairness} and {Explainability} in {Supervised} {Learning}},
    isbn = {978-1-4503-9352-2},
    url = {https://dl.acm.org/doi/10.1145/3531146.3533236},
    doi = {10.1145/3531146.3533236},
    booktitle = {2022 {ACM} {Conference} on {Fairness}, {Accountability}, and {Transparency}},
    publisher = {ACM},
    author = {Grabowicz, Przemyslaw A. and Perello, Nicholas and Mishra, Aarshee},
    month = jun,
    year = {2022},
    note = {arXiv: 2204.02947},
    pages = {1905--1916},
}

@article{coons2022platform,
    title = {Platform Accountability and Transparency Act},
    journal = {Actions - S.1876 - 118th Congress (2023-2024)},
    author = {Coons, Chris and Portman, Rob and Klobuchar, Amy and Cassidy, Bill},
    year = {2023},
}

@article{Gauthier2026ThePE,
  title={The political effects of X's feed algorithm.},
  author={Germain Gauthier and Roland Hodler and Philine Widmer and Ekaterina Zhuravskaya},
  journal={Nature},
  year={2026},
  url={https://api.semanticscholar.org/CorpusID:285768438}
}

@incollection{broersma2015tipping,
  title={Tipping the balance of power: Social media and the transformation of political journalism},
  author={Broersma, Marcel and Graham, Todd},
  booktitle={The Routledge companion to social media and politics},
  pages={89--103},
  year={2015},
  publisher={Routledge}
}

@article{oschatz2022twitter,
  title={Twitter in the news: An analysis of embedded tweets in political news coverage},
  author={Oschatz, Corinna and Stier, Sebastian and Maier, J{\"u}rgen},
  journal={Digital Journalism},
  volume={10},
  number={9},
  pages={1526--1545},
  year={2022},
  publisher={Taylor \& Francis}
}

@article{guess2023social,
  title={How do social media feed algorithms affect attitudes and behavior in an election campaign?},
  author={Guess, Andrew M and Malhotra, Neil and Pan, Jennifer and Barber{\'a}, Pablo and Allcott, Hunt and Brown, Taylor and Crespo-Tenorio, Adriana and Dimmery, Drew and Freelon, Deen and Gentzkow, Matthew and others},
  journal={Science},
  volume={381},
  number={6656},
  pages={398--404},
  year={2023},
  publisher={American Association for the Advancement of Science}
}

@article{cetina2019algorithms,
  title={Algorithms and the news: Social media platforms as news publishers and distributors},
  author={Cetina Presuel, Rodrigo and Sierra, Jos{\'e} Manuel Mart{\'\i}nez},
  journal={Cetina Presuel, R., \& Mart{\'\i}nez Sierra, J.(2019). Algorithms and the News: Social Media Platforms as News Publishers and Distributors. Revista De Comunicaci{\'o}n},
  volume={18},
  number={2},
  pages={261--285},
  year={2019}
}

@article{diakopoulos2015algorithmic,
  title={Algorithmic accountability: Journalistic investigation of computational power structures},
  author={Diakopoulos, Nicholas},
  journal={Digital journalism},
  volume={3},
  number={3},
  pages={398--415},
  year={2015},
  publisher={Taylor \& Francis}
}

@article{burrell2016machine,
  title={How the machine ‘thinks’: Understanding opacity in machine learning algorithms},
  author={Burrell, Jenna},
  journal={Big data \& society},
  volume={3},
  number={1},
  pages={2053951715622512},
  year={2016},
  publisher={Sage Publications Sage UK: London, England}
}

@article{bandy2021problematic,
  title={Problematic machine behavior: A systematic literature review of algorithm audits},
  author={Bandy, Jack},
  journal={Proceedings of the acm on human-computer interaction},
  volume={5},
  number={CSCW1},
  pages={1--34},
  year={2021},
  publisher={ACM New York, NY, USA}
}

@article{bakshy2015exposure,
  title={Exposure to ideologically diverse news and opinion on Facebook},
  author={Bakshy, Eytan and Messing, Solomon and Adamic, Lada A},
  journal={Science},
  volume={348},
  number={6239},
  pages={1130--1132},
  year={2015},
  publisher={American Association for the Advancement of Science}
}

@article{galeazzi2024revealing,
  title={Revealing the secret power: How algorithms can influence content visibility on social media},
  author={Galeazzi, Alessandro and Paudel, Pujan and Conti, Mauro and De Cristofaro, Emiliano and Stringhini, Gianluca},
  journal={arXiv e-prints},
  pages={arXiv--2410},
  year={2024}
}

@article{huszar2022algorithmic,
  title={Algorithmic amplification of politics on Twitter},
  author={Husz{\'a}r, Ferenc and Ktena, Sofia Ira and O’Brien, Conor and Belli, Luca and Schlaikjer, Andrew and Hardt, Moritz},
  journal={Proceedings of the national academy of sciences},
  volume={119},
  number={1},
  pages={e2025334119},
  year={2022},
  publisher={National Academy of Sciences}
}

@article{milli2025engagement,
  title={Engagement, user satisfaction, and the amplification of divisive content on social media},
  author={Milli, Smitha and Carroll, Micah and Wang, Yike and Pandey, Sashrika and Zhao, Sebastian and Dragan, Anca D},
  journal={PNAS nexus},
  volume={4},
  number={3},
  pages={pgaf062},
  year={2025},
  publisher={Oxford University Press US}
}

@inproceedings{ye2025auditing,
  title={Auditing political exposure bias: Algorithmic amplification on Twitter/X during the 2024 US presidential election},
  author={Ye, Jinyi and Luceri, Luca and Ferrara, Emilio},
  booktitle={Proceedings of the 2025 ACM Conference on Fairness, Accountability, and Transparency},
  pages={2349--2362},
  year={2025}
}

@article{tjaden2025does,
  title={Does the TikTok feed lean right? Exposure to Political Party Content among non-partisan users during regional and federal elections in Germany},
  author={Tjaden, Jasper and Wolfgram, Johannes and Philipp, Aaron and Wei{\ss}mann, Sarah and Bobzien, Licia and Kohler, Ulrich and Verwiebe, Roland},
  journal={Center for Open Science. https://doi. org/10.31235/osf. io/7vdex\_v1},
  year={2025}
}

@misc{x2023transparency,
  author       = {{X}},
  title        = {A New Era of Transparency for {Twitter}},
  year         = {2023},
  month        = mar,
  howpublished = {X Blog},
  url          = {https://blog.x.com/en_us/topics/company/2023/a-new-era-of-transparency-for-twitter},
  note         = {Published March 31, 2023}
}

@article{metaxa2021auditing,
  title={Auditing algorithms: Understanding algorithmic systems from the outside in},
  author={Metaxa, Dana{\"e} and Park, Joon Sung and Robertson, Ronald E and Karahalios, Karrie and Wilson, Christo and Hancock, Jeff and Sandvig, Christian},
  journal={Foundations and Trends{\textregistered} in Human--Computer Interaction},
  volume={14},
  number={4},
  pages={272--344},
  year={2021},
  publisher={Emerald Publishing Limited}
}

@article{haroon2023auditing,
  title={Auditing YouTube’s recommendation system for ideologically congenial, extreme, and problematic recommendations},
  author={Haroon, Muhammad and Wojcieszak, Magdalena and Chhabra, Anshuman and Liu, Xin and Mohapatra, Prasant and Shafiq, Zubair},
  journal={Proceedings of the national academy of sciences},
  volume={120},
  number={50},
  pages={e2213020120},
  year={2023},
  publisher={National Academy of Sciences}
}

@article{hosseinmardi2024causally,
  title={Causally estimating the effect of YouTube’s recommender system using counterfactual bots},
  author={Hosseinmardi, Homa and Ghasemian, Amir and Rivera-Lanas, Miguel and Horta Ribeiro, Manoel and West, Robert and Watts, Duncan J},
  journal={Proceedings of the national academy of sciences},
  volume={121},
  number={8},
  pages={e2313377121},
  year={2024},
  publisher={National Academy of Sciences}
}

@article{bouchaud2023crowdsourced,
  title={Crowdsourced audit of Twitter’s recommender systems},
  author={Bouchaud, Paul and Chavalarias, David and Panahi, Maziyar},
  journal={Scientific Reports},
  volume={13},
  number={1},
  pages={16815},
  year={2023},
  publisher={Nature Publishing Group UK London}
}

@article{gonzalez2023asymmetric,
  title={Asymmetric ideological segregation in exposure to political news on Facebook},
  author={Gonz{\'a}lez-Bail{\'o}n, Sandra and Lazer, David and Barber{\'a}, Pablo and Zhang, Meiqing and Allcott, Hunt and Brown, Taylor and Crespo-Tenorio, Adriana and Freelon, Deen and Gentzkow, Matthew and Guess, Andrew M and others},
  journal={Science},
  volume={381},
  number={6656},
  pages={392--398},
  year={2023},
  publisher={American Association for the Advancement of Science}
}

@article{chen2021neutral,
  title={Neutral bots probe political bias on social media},
  author={Chen, Wen and Pacheco, Diogo and Yang, Kai-Cheng and Menczer, Filippo},
  journal={Nature communications},
  volume={12},
  number={1},
  pages={5580},
  year={2021},
  publisher={Nature Publishing Group UK London}
}

@article{narayanan2023understanding,
  title={Understanding social media recommendation algorithms},
  author={Narayanan, Arvind},
  year={2023}
}

@article{brady2017emotion,
  title={Emotion shapes the diffusion of moralized content in social networks},
  author={Brady, William J and Wills, Julian A and Jost, John T and Tucker, Joshua A and Van Bavel, Jay J},
  journal={Proceedings of the National Academy of Sciences},
  volume={114},
  number={28},
  pages={7313--7318},
  year={2017},
  publisher={National Academy of Sciences}
}

@article{rathje2021out,
  title={Out-group animosity drives engagement on social media},
  author={Rathje, Steve and Van Bavel, Jay J and Van Der Linden, Sander},
  journal={Proceedings of the national academy of sciences},
  volume={118},
  number={26},
  pages={e2024292118},
  year={2021},
  publisher={National Academy of Sciences}
}

@article{germano2026ranking,
  title={Ranking for engagement: How social media algorithms fuel misinformation and polarization},
  author={Germano, Fabrizio and G{\'o}mez, Vicen{\c{c}} and Sobbrio, Francesco},
  journal={Journal of Public Economics},
  volume={255},
  pages={105589},
  year={2026},
  publisher={Elsevier}
}

@article{ferrara2016rise,
  title={The rise of social bots},
  author={Ferrara, Emilio and Varol, Onur and Davis, Clayton and Menczer, Filippo and Flammini, Alessandro},
  journal={Communications of the ACM},
  volume={59},
  number={7},
  pages={96--104},
  year={2016},
  publisher={ACM New York, NY, USA}
}

@article{keller2020political,
  title={Political astroturfing on Twitter: How to coordinate a disinformation campaign},
  author={Keller, Franziska B and Schoch, David and Stier, Sebastian and Yang, JungHwan},
  journal={Political communication},
  volume={37},
  number={2},
  pages={256--280},
  year={2020},
  publisher={Taylor \& Francis}
}

@inproceedings{mislove2011understanding,
  title={Understanding the demographics of Twitter users},
  author={Mislove, Alan and Lehmann, Sune and Ahn, Yong-Yeol and Onnela, Jukka-Pekka and Rosenquist, James},
  booktitle={Proceedings of the international AAAI conference on web and social media},
  volume={5},
  number={1},
  pages={554--557},
  year={2011}
}

@article{mellon2017twitter,
  title={Twitter and Facebook are not representative of the general population: Political attitudes and demographics of British social media users},
  author={Mellon, Jonathan and Prosser, Christopher},
  journal={Research \& Politics},
  volume={4},
  number={3},
  pages={2053168017720008},
  year={2017},
  publisher={SAGE Publications Sage UK: London, England}
}

@article{ibrahim2026systematic,
  title={Systematic partisan content skews in TikTok during the 2024 US elections},
  author={Ibrahim, Hazem and Jang, HyunSeok Daniel and Aldahoul, Nouar and Kaufman, Aaron R and Rahwan, Talal and Zaki, Yasir},
  journal={Nature},
  pages={1--8},
  year={2026},
  publisher={Nature Publishing Group UK London}
}

@article{carrasco2025social,
  title={Social identity theory and algorithmic bias: ingroup and outgroup acrophily in recommender systems},
  author={Carrasco-Farr{\'e}, Carlos and Grimaldi, Didier and Torrens, Marc and Longobuco, Enzo},
  journal={Journal of Management Information Systems},
  volume={42},
  number={4},
  pages={1017--1054},
  year={2025},
  publisher={Taylor \& Francis}
}

@article{nyhan2023like,
  title={Like-minded sources on Facebook are prevalent but not polarizing},
  author={Nyhan, Brendan and Settle, Jaime and Thorson, Emily and Wojcieszak, Magdalena and Barber{\'a}, Pablo and Chen, Annie Y and Allcott, Hunt and Brown, Taylor and Crespo-Tenorio, Adriana and Dimmery, Drew and others},
  journal={Nature},
  volume={620},
  number={7972},
  pages={137--144},
  year={2023},
  publisher={Nature Publishing Group UK London}
}

@misc{socialamp2025verification,
  author       = {{SocialAmp}},
  title        = {Why {TikTok} Verification Is Important for Influencers},
  year         = {2025},
  month        = feb,
  howpublished = {SocialAmp Blog},
  note         = {Published February 3, 2025}
}

@article{khawar2025analyzing,
  title={Analyzing sensationalism in news on Twitter (X): Clickbait journalism by legacy vs. online-native outlets and the consequences for user engagement},
  author={Khawar, Salman and Boukes, Mark},
  journal={Digital Journalism},
  volume={13},
  number={8},
  pages={1482--1502},
  year={2025},
  publisher={Taylor \& Francis}
}

@misc{ec2025delegated,
  author = {{European Commission}},
  title = {Commission Delegated Regulation (EU) 2025/2050 supplementing Regulation (EU) 2022/2065 by laying down the technical conditions and procedures under which providers of very large online platforms and very large online search engines are to share data with vetted researchers},
  year = {2025}, howpublished = {Digital Services Act, Article 40}
}

@misc{ec2026recommender,
  author = {{European Commission}},
  title = {Commission investigates Grok and {X's} recommender systems under the Digital Services Act},
  year = {2026}, month = jan, note = {Press release, 26 January 2026},
  howpublished = {\url{https://digital-strategy.ec.europa.eu/en/news/commission-investigates-grok-and-xs-recommender-systems-under-digital-services-act}}
}

@misc{dfrlab2025musk,
  author       = {Scott, Mark and Marsh, Oliver},
  title        = {The Musk Effect: Assessing {X}'s Impact on Germany's Election Discourse},
  year         = {2025},
  month        = feb,
  day          = {20},
  howpublished = {Digital Forensic Research Lab and AlgorithmWatch},
  url          = {https://dfrlab.org/2025/02/20/the-musk-effect-xs-impact-on-germanys-election/}
}

@misc{bundestag2021seating,
  author       = {{Deutscher Bundestag}},
  title        = {Sitzordnung im Plenarsaal des Bundestages},
  year         = {2021},
  month        = dec,
  note         = {Drucksache 20/268, 14 December 2021},
  url          = {https://dserver.bundestag.de/btd/20/002/2000268.pdf}
}

@misc{bundestag2024seating,
  author       = {{Deutscher Bundestag}},
  title        = {Anerkennung und Rechtsstellung der Gruppen {Die Linke} und {BSW}},
  year         = {2024},
  month        = feb,
  note         = {1 February 2024},
  url          = {https://www.bundestag.de/presse/hib/kurzmeldungen-988574}
}

@techreport{tangian2025spectrum,
  author       = {Tangian, Andranik S.},
  title        = {Analysis of the 2025 {Bundestag} elections. {Part} 4 of 4: {Changes} in the {German} political spectrum},
  institution  = {Karlsruhe Institute of Technology, Department of Economics and Management},
  address      = {Karlsruhe, Germany},
  type         = {Working Paper Series in Economics},
  number       = {170},
  year         = {2025},
  month        = jun,
  url          = {https://econpapers.wiwi.kit.edu/downloads/WP%20170_FINAL.pdf}
}

@techreport{winclawska2025radical,
  author       = {Winc{\l}awska, Maria},
  title        = {Radical Turn, Fragile Democracy: {Poland} After the 2025 Presidential Election},
  institution  = {Jan Nowak-Jeziora{\'n}ski College of Eastern Europe},
  address      = {Wroc{\l}aw, Poland},
  type         = {Policy Paper},
  year         = {2025},
  month        = oct,
  isbn         = {978-837893-355-9},
  note         = {Edited by Adam Balcer},
  url          = {https://www.kew.org.pl/wp-content/uploads/2025/10/Protecting-European-Values_Radical_Turn_OK.pdf}
}

@article{taylor2025how,
  title = {How {Elon} {Musk} used {X} to amplify {Germany}’s far right ahead of election},
  issn = {0190-8286},
  url = {https://www.washingtonpost.com/world/2025/02/20/musk-germany-election-afd-x-twitter/},
  language = {en-US},
  urldate = {2026-10-25},
  journal = {The Washington Post},
  author = {Taylor, Adam and Merrill, Jeremy B. and Ramos, Adrián Blanco},
  month = feb,
  year = {2025},
}

@book{pearl2016causal,
  title = {Causal {Inference} in {Statistics}: {A} {Primer}},
  author = {Pearl, Judea and Glymour, Madelyn and Jewell, Nicolas P.},
  year = {2016},
  note = {Publication Title: Wiley},
}

\appendix
\setcounter{figure}{0}
\renewcommand{\thefigure}{S\arabic{figure}}
\setcounter{table}{0}
\renewcommand{\thetable}{S\arabic{table}}

\section{Wikipedia Political-Position Categories}
\label{app:wikipedia_ideology}

Tables~\ref{tab:wikipedia_germany} and~\ref{tab:wikipedia_poland} reproduce the political-position categories in the English Wikipedia infoboxes as of January 1, 2025 and May 1, 2025, respectively. For each article, we use the latest revision at or before 00:00 UTC on the respective date. Party names link to these permanent revisions; the third column gives the revision date. The entries are qualitative labels, not numerical scores, and their ties and overlapping ranges do not uniquely determine the display order used in the manuscript.

\begin{table}[htbp]
\centering
\caption{Wikipedia political-position categories for Germany as of January 1, 2025.}
\label{tab:wikipedia_germany}
\begin{tabular}{@{}p{0.23\columnwidth}p{0.43\columnwidth}p{\dimexpr0.34\columnwidth-4\tabcolsep\relax}@{}}
\toprule
\textbf{Party} & \textbf{Political position} & \textbf{Revision date} \\
\midrule
\href{https://en.wikipedia.org/w/index.php?oldid=1266429324}{BSW} & Left-wing to far-left & 2024-12-31 \\
\href{https://en.wikipedia.org/w/index.php?oldid=1264311999}{Die Linke} & Left-wing & 2024-12-21 \\
\href{https://en.wikipedia.org/w/index.php?oldid=1266427613}{SPD} & Centre-left & 2024-12-31 \\
\href{https://en.wikipedia.org/w/index.php?oldid=1264877877}{Greens} & Centre-left & 2024-12-24 \\
\href{https://en.wikipedia.org/w/index.php?oldid=1266132650}{FDP} & Centre-right & 2024-12-30 \\
\href{https://en.wikipedia.org/w/index.php?oldid=1264931990}{CDU} & Centre-right & 2024-12-24 \\
\href{https://en.wikipedia.org/w/index.php?oldid=1265642326}{CSU} & Centre-right to right-wing & 2024-12-27 \\
\href{https://en.wikipedia.org/w/index.php?oldid=1266427654}{AfD} & Far-right & 2024-12-31 \\
\bottomrule
\end{tabular}
\end{table}

\begin{table}[htbp]
\centering
\caption{Wikipedia political-position categories for Poland as of May 1, 2025.}
\label{tab:wikipedia_poland}
\begin{tabular}{@{}p{0.23\columnwidth}p{0.43\columnwidth}p{\dimexpr0.34\columnwidth-4\tabcolsep\relax}@{}}
\toprule
\textbf{Party} & \textbf{Political position} & \textbf{Revision date} \\
\midrule
\href{https://en.wikipedia.org/w/index.php?oldid=1288051901}{Razem} & Centre-left to left-wing & 2025-04-30 \\
\href{https://en.wikipedia.org/w/index.php?oldid=1287986651}{Nowa Lewica} & Centre-left & 2025-04-29 \\
\href{https://en.wikipedia.org/w/index.php?oldid=1286106104}{Bezpartyjni} & Centre-left & 2025-04-17 \\
\href{https://en.wikipedia.org/w/index.php?oldid=1286440881}{Polska 2050} & Centre to centre-right & 2025-04-19 \\
\href{https://en.wikipedia.org/w/index.php?oldid=1287092091}{KO (alliance)} & Big tent & 2025-04-23 \\
\href{https://en.wikipedia.org/w/index.php?oldid=1287803763}{PiS} & Right-wing & 2025-04-28 \\
\href{https://en.wikipedia.org/w/index.php?oldid=1286694572}{Konfederacja} & Far-right & 2025-04-21 \\
\href{https://en.wikipedia.org/w/index.php?oldid=1288021814}{Korona} & Far-right & 2025-04-29 \\
\bottomrule
\end{tabular}
\end{table}

The KO revision describes its largest member, Civic Platform, as broadly centre-right, while its smaller members range from centre-right to left-wing. This description informs KO's placement in the manuscript's ideological ordering.

\section{Nonlinear Model and Affiliation Interpretation}
\label{app:model_interpretation}

Model~3 is a gradient boosting regressor implemented using the Sklearn library in Python,\footnote{\url{https://scikit-learn.org/stable/modules/generated/sklearn.ensemble.GradientBoostingRegressor.html}}
\begin{equation}
\widehat{y}(\mathbf{x}_i,\mathbf{z}_i)
=b+\sum_{m=1}^{M}\nu h_m(\mathbf{x}_i,\mathbf{z}_i),
\end{equation}
where $h_m$ is a regression tree, $M$ is the number of trees, and $\nu$ is the learning rate. The vectors $\mathbf{x}_i$ and $\mathbf{z}_i$ contain the non-party predictors and affiliation indicators, respectively.

\end{document}